\documentclass[preprint]{elsarticle}

\usepackage{amssymb}
\usepackage{amsmath}

\usepackage{amsfonts}
\usepackage{listings}
\usepackage{graphicx}
\usepackage{url}
\usepackage{xcolor}
\usepackage[hidelinks]{hyperref}
\usepackage{soul}
\usepackage{inconsolata}
\usepackage{tcolorbox}
\usepackage{enumitem}
\usepackage{booktabs}
\usepackage{todonotes}
\usepackage{tabularx}
\usepackage{makecell}
\usepackage{listing}
\usepackage{float}

\journal{Journal of Systems and Software}

\definecolor{javapurple}{rgb}{0.5,0,0.35} 
\definecolor{keyword}{RGB}{50,50,255} 
\definecolor{delim}{RGB}{20,105,176}
\definecolor{comment}{RGB}{63,127,95} 
\colorlet{punct}{red!60!black}
\colorlet{numb}{magenta!60!black}

\lstdefinelanguage{athena}{
  morekeywords={
    FSet, Schema, Root, Entity, entity, Common, Variation, Identifier, Date,
    String, List, Number, Ref, Aggr, Timestamp, Integer, Decimal, Boolean, SQL,
    CREATE, TABLE, VARCHAR, NOT, NULL, FOREIGN, PRIMARY, KEY, REFERENCES,
    as, U, in, Import, Option
  },
  sensitive=true,
  morecomment=[l]{//},
  morecomment=[s]{/*}{*/},
  morestring=[b]"
}

\lstdefinelanguage{orion}{
  morekeywords={
    operations, USING, CAST, ATTR, TO, DELETE, ADAPT, ENTITY, PROMOTE, NEST,
    MORPH, AGGR, RENAME, ADD, REF, COPY, WHERE, CARD, rmId, rmEntity,
    Identifier, String, Number, AS, MULT, UNNEST, Double, Boolean, Date, 
    Decimal, DELVAR, Timestamp,
    Ref, Aggr 
  },
  morestring=[b]',
  morestring=[b]",
  comment=[l]{//},
  morecomment=[s]{/*}{*/}
}

\lstdefinelanguage{codeql}{
  morekeywords={
    IMPORT, FROM, WHERE, AND, OR, SELECT
  },
  morestring=[b]',
  morestring=[b]",
  comment=[l]{//},
  morecomment=[s]{/*}{*/}
}

\lstdefinelanguage{javascript}{
  keywords={
    typeof, new, true, false, catch, function, return, null, catch,
    switch, var, if, in, while, do, else, case, break, type, required, default,
    undefined, require, ref, enum, min, max, async, try, finally, await, const, import
  },
  ndkeywords={class, export, boolean, throw, implements, import, this},
  morestring=[b]',
  morestring=[b]",
  comment=[l]{//},
  morecomment=[s]{/*}{*/}
}

\lstdefinelanguage{json}{
  commentstyle=\color{javapurple},
  stringstyle=\color{keyword},
  string=[s]{"}{"},
  comment=[l]{:\ "},
  morecomment=[l]{:"},
  literate=
   *{0}{{{\color{numb}0}}}{1}
    {1}{{{\color{numb}1}}}{1}
    {2}{{{\color{numb}2}}}{1}
    {3}{{{\color{numb}3}}}{1}
    {4}{{{\color{numb}4}}}{1}
    {5}{{{\color{numb}5}}}{1}
    {6}{{{\color{numb}6}}}{1}
    {7}{{{\color{numb}7}}}{1}
    {8}{{{\color{numb}8}}}{1}
    {9}{{{\color{numb}9}}}{1}
}

\lstdefinestyle{athenaStyle}{
  language=athena,
  basicstyle=\scriptsize\ttfamily,
  keywordstyle=\bfseries\rmfamily\color{blue},
  commentstyle=\itshape,
  columns=fullflexible,
  keepspaces=true,
  frame=single 
}

\lstdefinestyle{orionStyle}{
  language=orion,
  basicstyle=\footnotesize\ttfamily,
  columns=fullflexible,
  keepspaces=true
  keywordstyle=\bfseries\color{blue},
  commentstyle=\itshape\color{gray}
}

\lstdefinestyle{codeqlStyle}{
  language=codeql,
  basicstyle=\footnotesize\ttfamily,
  columns=fullflexible,
  keepspaces=true
}

\lstdefinestyle{jsStyle}{
  language=javascript,
  basicstyle=\footnotesize\ttfamily,
  columns=fullflexible,
  keepspaces=true,
  numbers=left,         
  stepnumber=1
}

\lstdefinestyle{jsonStyle}{
  language=json,
  basicstyle=\scriptsize\ttfamily,
  columns=fullflexible,
  keepspaces=true
}

\def\uschema{\leavevmode{\hbox{U-Schema}}}

\begin{document}

\begin{frontmatter}

\title{A Generative and CI-Oriented Approach to Code Impact Analysis for Database Schema Evolution}

\author{Jes\'us Garc\'ia Molina}
\ead{jmolina@um.es}

\author{Jos\'e Ram\'on Hoyos}
\ead{jose.hoyos@um.es}

\author{Mar\'ia Jos\'e Ort\'in Ibañez}
\ead{mjortin@um.es }

\author{Antonio P\'erez}
\ead{a.perezserrano1@um.es}


\address{Faculty of Computer Science, University of Murcia, 30100 Murcia, Spain}

\begin{abstract}
Database schema evolution may require corresponding changes to application code. 
Identifying the affected code constructs remains challenging, 
particularly when different database paradigms and persistence technologies are involved.
This paper presents OrionFlow, a generative and continuous-integration-oriented
approach to analysing the impact of database schema changes on application
code. Building on Orion, a language for specifying platform-independent 
schema change operations (SCOs), OrionFlow introduces a systematic method 
for deriving schema-aware code-impact rules. These rules relate SCOs 
to potentially affected source-code constructs 
and the developer actions that may be required.
A modular generator translates these operations into persistence-specific CodeQL queries, 
which are automatically executed within a GitHub Actions workflow 
to report potential impacts before schema changes are accepted.
The approach is instantiated for Java/Spring applications using 
JPA for relational databases and Spring Data MongoDB for document databases.

We evaluate OrionFlow on four applications across both persistence technologies. 
The primary final evaluation comprises 15 schema-change cases, 
with the implementation frozen and the corresponding cases, source-code scopes, 
and ground truth established before executing the detector. OrionFlow achieves 
a precision of 0.912, a recall of 0.872, and an F1 score of 0.892 
at the level of affected source-code constructs. 
Overall, the results support the effectiveness of OrionFlow 
in identifying code impacts across the evaluated persistence technologies 
and its feasibility for integration into continuous integration workflows, 
while highlighting limitations involving indirect dependencies 
and string-encoded schema references.

\end{abstract}




\end{frontmatter}


\section{Introduction}
\label{sec:introduction}

\begin{figure}[!ht]
  \centering
  \includegraphics[width=0.65\linewidth]{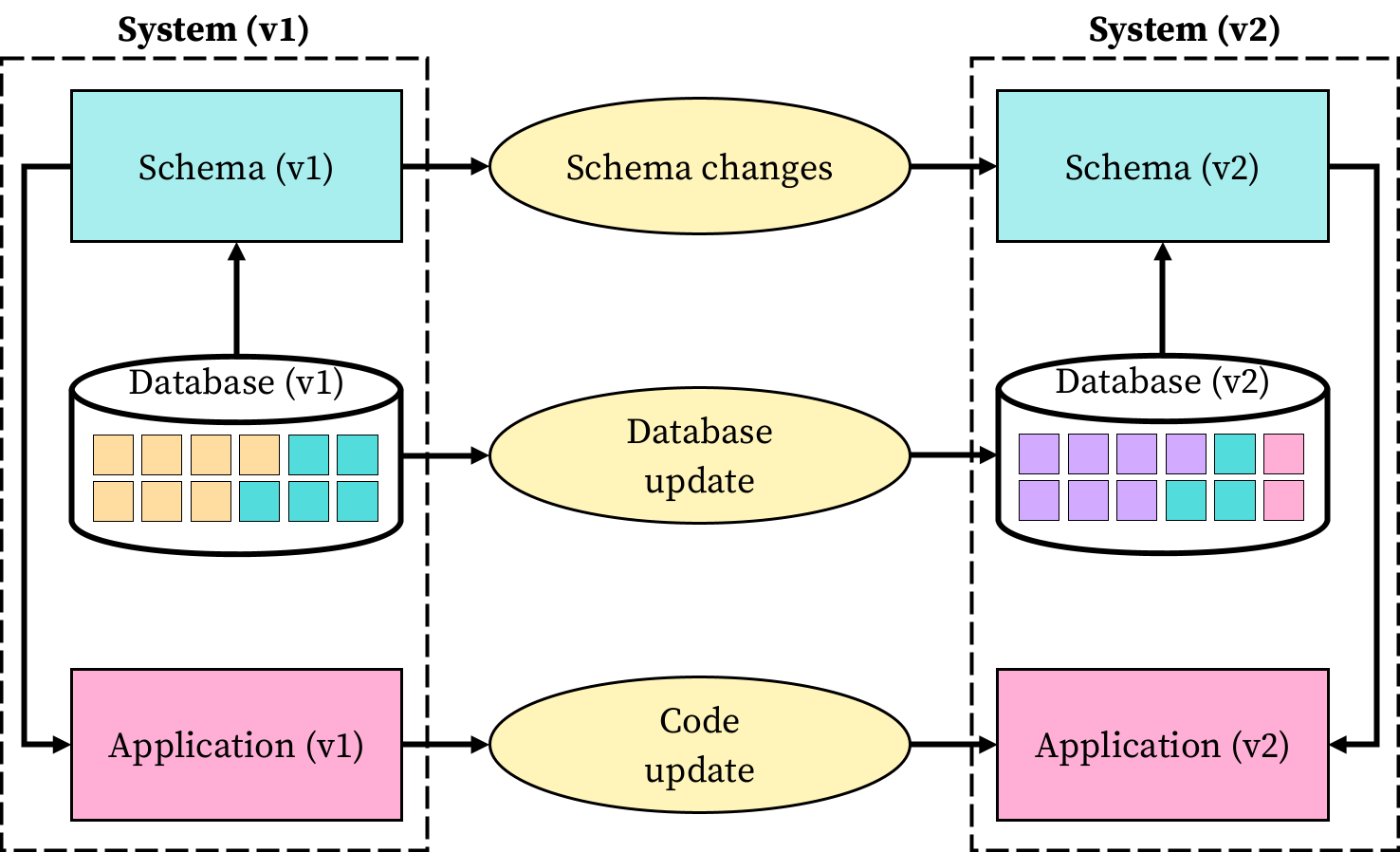}
  \caption{Data and code co-evolution when the schema changes.}
  \label{fig:intro}
\end{figure}

Modern software systems evolve continuously, and database schemas 
must adapt to new requirements, domain changes, or refactoring needs. 
When a schema evolves, stored data and the application code that depends 
on the affected schema elements may also need to evolve to preserve consistency, 
as illustrated in Figure~\ref{fig:intro}. Schema changes may affect different 
application-code constructs, including API calls, query expressions, 
ORM mappings, and data-access layers. Identifying these constructs 
and determining the required adaptations can be challenging, particularly 
when schema dependencies are distributed throughout the application. 
Empirical studies have shown that schema changes are frequently 
accompanied by modifications to application code and that both artefacts 
are not always evolved in a fully synchronized manner~\cite{qiu2013,vassiliadis2023}.
This work addresses the problem of automatically identifying 
application-code constructs affected by database schema changes 
and reporting them to developers before the changes are applied, 
rather than performing the subsequent code adaptation.

Schema evolution has been studied for decades across different database
paradigms, including relational~\cite{hainaut2006,curino2013} 
and object-oriented databases~\cite{banerjee-ooevolution1987}, 
and, more recently, NoSQL databases~\cite{klettke-bigdata2016,scherzinger2015controvol,alberto-2024-Orion}.
The problem has also been addressed in hybrid polystores~\cite{fink2020}
and multi-model databases~\cite{holubova-evolution2021}.

Supporting schema evolution across heterogeneous database technologies
raises the question of whether evolution mechanisms should be developed
independently for each data model or built on a common abstraction.
Unified representations can reduce the effort required to develop
database-independent tooling by capturing common schema concepts while
preserving model-specific features. Generic metamodels such as
DB-Main~\cite{HainautDBMain}, TyphonML~\cite{TyphonML-TR-2018},
and \uschema{}~\cite{carlos-2022-uschema} illustrate this strategy and
have been used to support schema manipulation and evolution across
different data models.

In our previous work, we introduced \uschema{}~\cite{carlos-2022-uschema},
a unified metamodel capable of representing relational systems and the
four main NoSQL data models. Around this metamodel, we developed a
family of database-independent languages: Athena~\cite{alberto-2021-athena}
for unified schema definition, SkiQL~\cite{carlos-skiql-2022} for
querying and analysing schemas, and Orion~\cite{alberto-2024-Orion}
for specifying and executing platform-independent schema changes.
Orion is grounded on a taxonomy of schema change operations~(SCOs)
defined over \uschema{} and, given an Orion script, evolves the schema
represented as a \uschema{} model while generating the
platform-specific operations required to migrate the stored data.
Application code affected by these changes, however, is not
automatically analysed or adapted by Orion.

The impact of schema changes on application code has been addressed 
through schema-change impact analysis~\cite{maule2008,meurice2016detecting,liang2025} 
and, in some cases, automatic adaptation of affected queries 
or code~\cite{curino2013,fink2020,xie2021}. 
These approaches demonstrate that schema changes can be propagated 
beyond the database layer, but typically address particular database models or 
persistence technologies. 
This leaves open the question of whether a platform-independent 
schema-change specification can systematically drive code-impact 
analysis across different persistence technologies and database 
paradigms, with the resulting analysis integrated into a CI workflow.


This paper addresses this question through \emph{OrionFlow},
which builds on our previous work on generating static-analysis queries in CodeQL 
from platform-independent Orion SCOs~\cite{alberto-2023-comonos}.
That initial work focused on MongoDB applications written
in JavaScript using Mongoose, and reported potentially affected source-code locations.
OrionFlow extends this mechanism through a modular and reusable
architecture designed for different persistence
technologies, integrating code-impact analysis into CI workflows.
This architecture separates reusable language-level 
and framework-level analysis rules 
from persistence-specific rules, which are  
complemented, when required by the SCO, with targeted 
data-flow and method-call analysis to detect indirect impacts. 

In this work, the architecture is instantiated for Java/Spring applications 
using JPA with relational databases and Spring Data MongoDB 
with document databases. For each supported Orion SCO, the generator produces 
the corresponding persistence-specific CodeQL queries, 
which can identify affected constructs such as persistence mappings, 
declarations, accessors, repository methods, query expressions, 
and related code elements.

This paper makes the following contributions:

\begin{itemize}

\item We present a three-step procedure for deriving schema-aware code-impact rules 
that relate platform-independent Orion SCOs to potentially affected application-code constructs, 
impact classes, and the actions that may be required.

\item We design and implement a modular architecture 
for generating schema-change-driven CodeQL queries. 
It separates reusable language- and framework-level analysis rules 
from persistence-specific rules, as demonstrated 
by its JPA and Spring Data MongoDB instantiations.


\item We integrate code-impact analysis into GitHub Actions CI 
through workflows that detect and report potential code impacts 
before a schema change is accepted and subsequently version 
the accepted Orion scripts.

\item We conduct an empirical evaluation on four applications covering
both persistence technologies and a diverse set of Orion SCOs. The
evaluation measures precision, recall, and F1 at the level of affected
source-code constructs and assesses the execution cost within the CI
workflow. 

\end{itemize}


The OrionFlow implementation and the artefacts supporting
the empirical evaluation are available in a replication
package\footnote{\url{https://github.com/modelum/orionflow-evaluation}}.

The remainder of this paper is organized as follows.
Section~\ref{sec:background} introduces the background on \uschema{},
Orion, CodeQL, and continuous integration.
Section~\ref{sec:related-work} discusses related work.
Section~\ref{sec:code-impact} presents the derivation of schema-aware
code-impact rules from Orion SCOs.
Section~\ref{sec:architecture-wfs} describes the OrionFlow architecture,
the generation of CodeQL analyses, and the CI workflows.
Section~\ref{sec:tech-instantiations} presents the JPA and Spring Data MongoDB
instantiations of the approach.
Section~\ref{sec:evaluation} reports the empirical evaluation, and
Section~\ref{sec:conclusions} concludes the paper and outlines future
directions.


\section{Background}
\label{sec:background}

This section summarizes the concepts and technologies on which 
our approach builds. We first introduce the \uschema{} unified metamodel 
and the Orion language for expressing platform-independent SCOs. 
We then present CodeQL, a declarative language for static code analysis. 
Finally, we briefly introduce continuous integration
and describe how GitHub Actions supports the execution of CodeQL analyses 
and the reporting of their results.

\subsection{U-Schema}
\label{sec:uschema}

\uschema{} is a unified data model that integrates the relational model 
and the most popular NoSQL data models: columnar, document, graph, and key-value. 
It includes elements traditionally used to build logical schemas, 
such as those found in the Entity–Relationship (ER) model~\cite{chen-er1976},
while organizing them in a way that accommodates 
the particularities of the different data models. 
\uschema{}  also supports concepts specific to some of these models, 
such as structural variation of types. A detailed description of \uschema{}  
can be found in~\cite{carlos-2022-uschema}.

A \uschema{} model (i.e., a logical schema) consists of a set of schema
types that can be \emph{entity types}, used to represent domain entities
in any database, or \emph{relationship types}, which represent relationships between entity types when such relationships are first-class elements 
of the underlying data model, such as associative tables in relational schemas 
or edges in graph schemas.

An entity type is defined by a set of features that can be structural or
logical. Structural features are simple  and multi-valued
attributes, and aggregation relationships, 
whereas logical features capture keys and reference
relationships between entities.
An entity type is \emph{non-root} if it is contained in another entity type 
through an aggregation; otherwise, it is \emph{root}.


\uschema{} supports two schema representation flavours. 
The \emph{full-variability} flavour explicitly represents the structural variations 
of each schema type, whereas the \emph{union-schema} flavour 
merges them into a single structure, 
marking as optional those features that are not present in all instances.

To illustrate the main concepts of \uschema{},
Listing~\ref{lst:bookstore-athena} shows the logical
schema of an online bookstore whose design is suitable
for a document-oriented database.
Books can be physical or electronic; 
users can save books for later review, 
and each order contains one or more purchased items. 
The schema is expressed using Athena~\cite{alberto-2021-athena},
the platform-independent schema definition language built on \uschema{}. 
Thus, although the schema reflects design decisions appropriate for a document database, 
it is specified using the same generic language that can be used 
to define schemas for other data models. 
For simplicity, this running example uses the union-schema flavour.

\begin{lstlisting}[style=athenaStyle,
  caption={Schema Example: Athena specification for an online bookstore.},
  label={lst:bookstore-athena}
]
Schema Bookstore: 1

Root entity Book {
  +id: Identifier,
  title: String,
  format: String in ("paperback","hardcover","ebook"),
  price: Decimal,
  publication_date: Date,
  authors: List<String>,
  genres: List<String>
}

Root entity User {
  +id: Identifier,
  name: String,
  email: String /^.+@.+\..+$/,
  saved: Aggr<SavedItem>*
}

Entity SavedItem {
  book: Ref<Book>&,
  saved_at: Timestamp
}

Root entity Order {
  +id: Identifier,
  user: Ref<User>&,
  created_at: Timestamp,
  status: String, 
  items: Aggr<OrderItem>+,
  total_amount: Decimal
}

Entity OrderItem {
  book: Ref<Book>&,
  quantity: Integer (1..999),
  unit_price: Decimal
}
\end{lstlisting}

In the Bookstore schema, \texttt{Book}, \texttt{User}, and \texttt{Order} 
are root entity types, whereas  \texttt{SavedItem} and  \texttt{OrderItem} 
are non-root entity types contained through aggregation features. 
References such as \texttt{Order.user}, \texttt{SavedItem.book}, and \texttt{OrderItem.book} 
express logical links between entity types. Aggregations such as \texttt{User.saved} 
and \texttt{Order.items} express containment relationships; 
in the document-oriented realization considered here, they correspond to embedded documents. 
Multiplicities \texttt{*} and \texttt{+} denote, respectively, 
zero-or-more and one-or-more contained elements. 
The \texttt{authors} and \texttt{genres} features illustrate multi-valued attributes, 
while \texttt{SavedItem} represents a book saved by a user together 
with the corresponding timestamp. 
In each of the three root entity types, the declaration
\texttt{+id: Identifier} specifies that \texttt{id} is a
key attribute (denoted by \texttt{+}), whose
\texttt{Identifier} type is mapped to a database-specific
type, such as \texttt{ObjectId} in MongoDB.


\subsection{Orion}
\label{sec:background-orion}

Schema evolution approaches commonly define a set of SCOs
and organize them according to the schema elements they affect~\cite{
banerjee-ooevolution1987,fink2020,holubova-evolution2021}. 
In our previous work~\cite{alberto-2024-Orion, alberto-er2021}, 
we defined a taxonomy of SCOs that mirrors the structure of \uschema{}, 
providing operations for the different kinds of schema elements represented 
by the metamodel: schema types, structural variations, and features, 
including attributes, references, and aggregates.

\begin{figure}[!ht]
  \centering
  \includegraphics[width=0.7\linewidth]{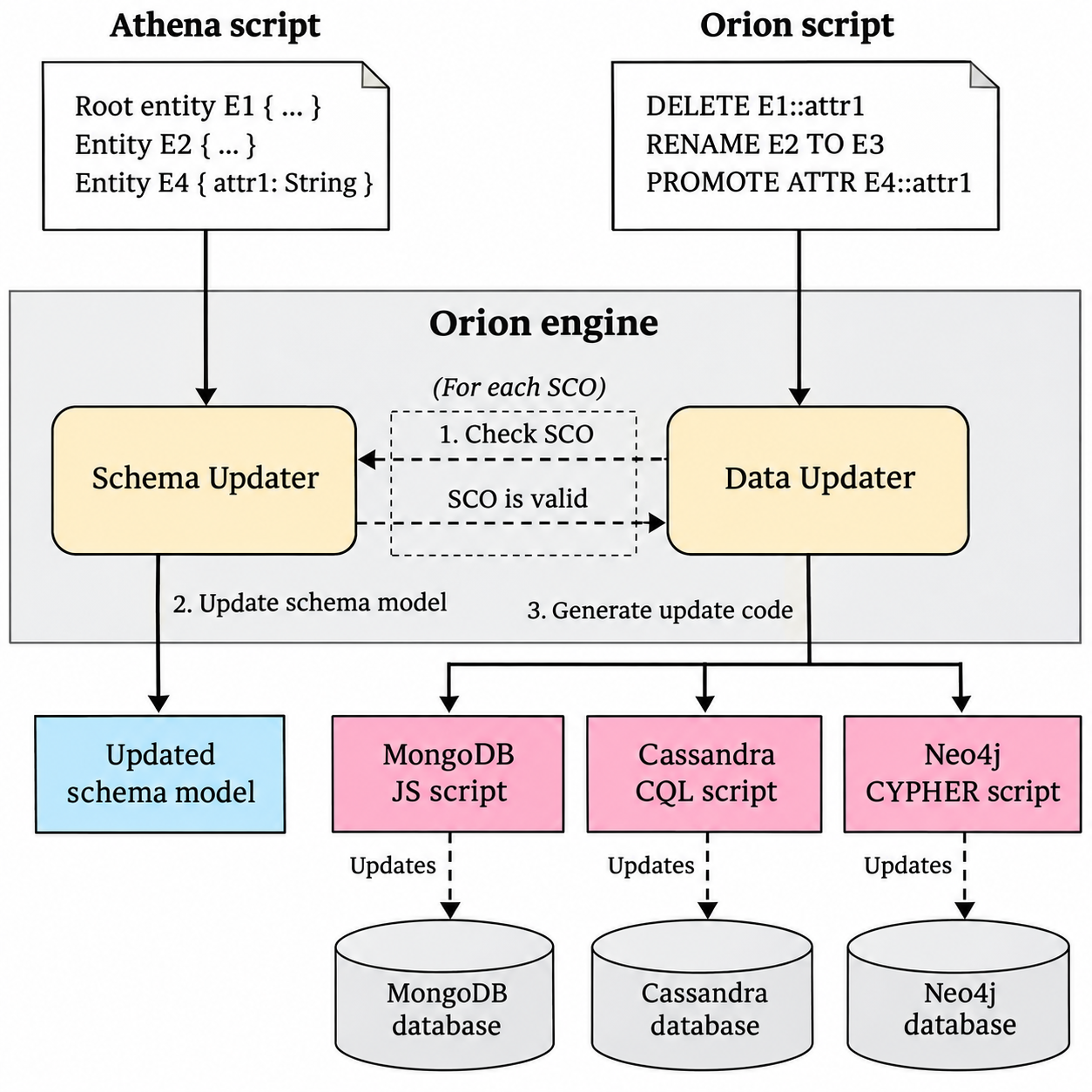}
  \caption{Original Orion engine: main components and information flow.}
  \label{fig:orion-engine}
\end{figure}

Based on this taxonomy, Orion is a textual domain-specific language for
specifying SCOs declaratively over \uschema{} models, independently of
the underlying database technology. Figure~\ref{fig:orion-engine}
summarizes the main components and information flow of the Orion engine.
The engine takes as input an Athena script describing 
the initial schema and an Orion script specifying the schema changes, 
which are parsed into \uschema{} and Orion models, respectively.
Alternatively, the initial \uschema{} model can be obtained 
from the database through the corresponding extraction or conversion
process~\cite{carlos-2022-uschema}. The engine comprises two main components: 
(i) a \emph{Schema Updater}, which applies the SCOs defined
in the script to produce the new schema version, 
and (ii) a \emph{Data Updater} for each supported database system, 
which validates each SCO with respect to the schema 
and generates the corresponding data migration script. 
As illustrated in the figure, the applicability 
of each SCO to the current schema
is first checked, then the schema model is updated, and finally the
database-specific migration code is generated. The original Orion
implementation provides Data Updaters for MongoDB (document),
Cassandra (columnar), and Neo4j (graph).

Listing~\ref{lst:bookstore-orion} illustrates an Orion script that applies
a sequence of SCOs to the \texttt{Bookstore} schema. The script first renames
the \texttt{Book.format} attribute and adds a new \texttt{rating} attribute.
It then updates the \texttt{SavedItem} structure by renaming the
\texttt{saved\_at} field. Several changes are applied to the \texttt{Order}
entity, including the addition of a delivery date and a type cast over
the \texttt{status} attribute to restrict its allowed values. The script
also introduces a new aggregation \texttt{User::profile} with country and
language information. Finally, \texttt{Order} is renamed to
\texttt{Purchase}, and a new entity \texttt{ArchivedPurchase} is added to
store historical data. When executed, the Orion engine produces the next
version of the schema and generates the required data migration code for
the supported database systems.
This example illustrates the declarative nature of Orion and the variety 
of SCOs that can be expressed in a platform-independent manner.

Other SCOs considered in this paper include
\texttt{SPLIT ENTITY}, which divides an entity type into
two new entity types by distributing its features;
\texttt{MOVE FEATURE}, which transfers a feature from one
entity type to another, removing it from the original type;
and \texttt{PROMOTE ATTRIBUTE}, which adds an existing
attribute to the entity's key.

While Orion provides automated support for schema and data co-evolution, 
this paper introduces OrionFlow, which extends this functionality 
by identifying source-code constructs that may be affected 
by schema changes, as detailed in the following sections.

\begin{lstlisting}[style=orionStyle,
  caption={Example of an Orion script applied to the \texttt{Bookstore} schema.},
  label={lst:bookstore-orion}
]
Bookstore_ops operations

USING Bookstore:1

RENAME ATTR Book::format TO type
ADD ATTR Book::rating: Number
RENAME ATTR SavedItem::saved_at TO saved_on

ADD ATTR Order::delivery_date: Date
CAST ATTR Order::status TO String in ("pending","paid","shipped","cancelled")

ADD AGGR User::profile: {
  country: String,
  language: String
} AS UserProfile

RENAME ENTITY Order TO Purchase

ADD ENTITY ArchivedPurchase: {
  +id: String,
  purchased_at: Timestamp,
  user: Ref<User>&,
  items: Aggr<OrderItem>+,
  total_amount: Decimal
}
\end{lstlisting}

\subsection{CodeQL} 
\label{sec:codeql}

CodeQL is a declarative, logic-based language for
static code analysis, currently maintained by GitHub.
A codebase is first compiled into a CodeQL database 
that captures syntactic and semantic information,  including 
abstract syntax tree (AST) nodes representing expressions and declarations, 
as well as type information, control-flow, and data-flow relations. 
Analysis is performed by writing queries that
retrieve program elements matching a given pattern, enabling the detection of
specific structural code constructs, anti-patterns, or potential vulnerabilities.

A CodeQL query follows a SQL-like structure based on \emph{select},
\emph{from}, and \emph{where} clauses. The \emph{from} clause declares
the program elements of interest (e.g., expressions, field accesses,
method calls), the \emph{where} clause specifies logical constraints
that these elements must satisfy, and the \emph{select} clause determines
the results to be reported. Predicates can be defined to structure
reusable conditions or capture domain-specific patterns. 
Such predicates can be organized into CodeQL library modules
and imported by multiple queries.

Listing~\ref{lst:codeql-example} illustrates this structure 
with a simple query that retrieves accesses to 
a field named \texttt{rating}.

\begin{lstlisting}[style=codeqlStyle,
  caption={A simple CodeQL query detecting accesses to a field named \texttt{rating}.},
  label={lst:codeql-example}
]
import java

from FieldAccess fa
where fa.getField().getName() = "rating"
select fa, "Access to field 'rating'"
\end{lstlisting}

CodeQL is well suited for our purposes for three reasons. 
First, it provides a syntactic and semantic representation of source code 
that can be queried in terms of program constructs such as method calls, 
field accesses, arguments, annotations, and object structures. 
This enables us to express the code patterns associated with the effects 
of Orion SCOs without relying on simple textual matching. 
Second, CodeQL queries can relate different program elements 
and reason about references expressed through intermediate variables, 
which is important for detecting schema elements that are not referenced 
directly by literals. Third, CodeQL is natively supported by GitHub 
and can be executed automatically as part of CI workflows. 
Its analysis results can be exported in SARIF (Static Analysis Results Interchange Format),
a standardized JSON-based format that enables findings to be published 
as code-scanning alerts and inspected by developers.

\subsection{Continuous Integration with GitHub Actions}
\label{sec:CI}

CI is a software engineering practice in which
changes committed to a shared version-control repository automatically
trigger a validation pipeline comprising tasks such as compilation,
static analysis, and testing~\cite{duvall-2007-CI}. By providing rapid
feedback, CI helps detect problems shortly after they are introduced and
supports incremental software evolution.

GitHub Actions is GitHub’s native platform for defining and executing 
CI workflows. These workflows are specified declaratively in YAML files 
and consist of one or more jobs, each composed of steps that execute scripts, 
tools, or reusable actions. They can be triggered by repository events 
such as commits and pull requests.

GitHub Actions provides native integration with CodeQL, allowing workflows
to build a CodeQL database for a project, execute analysis queries, and
report their findings as code-scanning alerts associated with the analysed
source code. These capabilities make GitHub Actions suitable for integrating
automated static analysis into CI workflows.


\section{Related Work}
\label{sec:related-work}

Database schema evolution has long been studied in relational
and object-oriented databases and, more recently, 
in NoSQL and heterogeneous data-management settings. 
Broad reviews of this literature are
provided by Brahmia et al.~\cite{brahmia2024} and
Litavsk{\'a} et al.~\cite{litavska2026}, while our
previous work on Orion~\cite{alberto-2024-Orion} provides a comparative
analysis of representative schema-evolution approaches spanning
relational, NoSQL, and multi-model settings.
In this section, we focus primarily on research addressing the
impact of schema evolution on application code, including empirical
studies, impact-analysis techniques, and approaches to automatic
code or query adaptation. We also briefly review relevant work on
NoSQL schema evolution and database evolution in CI/CD workflows,
before positioning OrionFlow with respect to these approaches.

\paragraph{Empirical studies of schema--code co-evolution}
Empirical studies have shown that database schemas and application code
frequently evolve together. Qiu et al.~\cite{qiu2013} analysed
the evolution histories of ten database applications and found that
schema changes are commonly accompanied by modifications to application
code, while the two artefacts are not always changed in a fully
synchronized manner. More recently, Vassiliadis et
al.~\cite{vassiliadis2023} studied schema and source-code evolution
across 195 open-source projects, providing further evidence of the
coupling between database and application evolution. These studies do
not propose mechanisms for locating or adapting the affected code, but
they provide empirical motivation for techniques that explicitly
analyse the consequences of schema changes on application software.

\paragraph{Schema-change impact analysis on application code}
The impact of database schema changes on dependent application code
has been investigated from different perspectives. An early approach
by Karahasanovi{\'c} and Sj{\o}berg~\cite{karahasanovic2001}
considered schema-change impact analysis for object-oriented databases,
using transitive-closure analysis to identify and visualize affected
application objects. In the relational setting, Gardikiotis and
Malevris~\cite{gardikiotis2006} proposed DaSIAn, which estimates
the impact of schema modifications on web applications by identifying
affected database accesses.

Maule et al.~\cite{maule2008} addressed the impact of relational
schema changes on object-oriented applications, where dependencies
between application code and schema elements are complicated by the
object--relational impedance mismatch. Their SUITE approach combines
program slicing with context-sensitive interprocedural data-flow
analysis to recover database interactions and derive dependencies
between source-code locations and schema elements. Schema-change
specific rules are then used to identify locations that may require
adaptation, distinguishing definite errors from warnings about
potentially affected behaviour.

Gardikiotis and Malevris  extended their line of work to
identify both affected source-code statements and affected test
suites~\cite{gardikiotis2009}. Their approach employs program
slicing over an extended program-dependence graph and was implemented
in the DATA tool. Grolinger and Capretz~\cite{grolinger2011}
followed a different, test-based strategy, in which database-related
unit tests are executed against the evolved schema and DBMS errors and
call stacks are used to locate affected application code. This latter
approach can expose dynamically constructed SQL when exercised by the
tests, but consequently depends on the availability and coverage of
suitable test cases.

Meurice et al.~\cite{meurice2016static} proposed a static analysis for
recovering traceability links between Java application code and
relational database elements across JDBC, Hibernate, and JPA, including
dynamically constructed queries. They subsequently used these
dependencies to support what-if analysis of schema
changes~\cite{meurice2016detecting}. Given a hypothetical change to a
table or column, the approach identifies source-code locations and ORM
mappings that may require adaptation and classifies the resulting
feedback as recommendations or warnings. The approach was evaluated on
three real applications, including OpenMRS and OSCAR, and considered
table and column deletion and renaming, as well as column type changes.

More recent approaches have revisited the problem in the context of
modern application frameworks and program analysis. EvolutionSaver
\cite{xie2021} extracts schema changes from Rails and Django
migration files and performs ORM-aware static analysis to detect code
that remains inconsistent with the evolved schema. For several kinds
of rename, deletion, and type changes, it can additionally generate
refactoring patches. DBridge~\cite{liang2025} takes a different
approach, constructing Java-to-database value flows across JDBC, JPA,
Hibernate, and Spring Data JPA. Schema-change impact analysis is one
client of this general pointer-analysis infrastructure: for column type
changes, DBridge traces dependencies from modified columns to affected
database-access sites and subsequent value flows. 
Its evaluation on ten Java applications shows the
usefulness of such cross-layer analysis.

\paragraph{Automatic adaptation and coupled evolution}
A second line of research goes beyond identifying affected code and
attempts to automatically adapt queries or database programs to an
evolved schema. PRISM/PRISM++~\cite{curino2013} represents
schema evolution through Schema Modification Operators (SMOs) and
Integrity Constraint Modification Operators (ICMOs), which provide
mappings between schema versions that can be used to migrate data and
rewrite legacy queries. MIGRATOR~\cite{wang2019} follows a
different strategy: given a source schema, a target schema, and a
database program expressed as SQL transactions, it synthesizes a
semantically equivalent program for the target schema. Rather than
requiring an explicit sequence of schema-modification operators,
MIGRATOR infers correspondences between the two schemas and uses them
to guide program synthesis.

Fink et al.~\cite{fink2020} address query adaptation in hybrid
polystores. Schema changes are expressed over a generic data model and
used to transform TyphonQL queries, distinguishing situations in which
a query remains valid, can be adapted automatically, requires developer
attention, or cannot be adapted. DeBinelle~\cite{scherzinger2021}
takes a complementary approach based on semantic patches that jointly
describe schema and application-code transformations. The specified
transformations can then be applied across different relational
database variants and source-code fragments. In contrast to
impact-analysis approaches, these techniques assume that the
adaptation itself can be represented or synthesized in a sufficiently
structured form; their main objective is therefore to produce the
evolved query or program rather than to identify the full set of
application-code constructs affected by a schema change.

\paragraph{Schema evolution in NoSQL systems}
Schema evolution has also received substantial attention in NoSQL and
multi-model settings, with approaches addressing schema-version
management, data migration, query adaptation, and evolution across
heterogeneous data models. Representative examples 
include Darwin~\cite{stoerl2022darwin},
which supports schema evolution and data migration in NoSQL systems,
and ControVol~\cite{scherzinger2015controvol}, which detects incompatibilities between changes in
application classes and legacy NoSQL data. A broader comparison of
relational, NoSQL, and multi-model schema-evolution approaches,
including their supported operations, data models, and evolution
capabilities, is provided in our previous work on
Orion~\cite{alberto-2024-Orion}. We therefore do not revisit that
literature here in detail, and focus instead on approaches that analyse
or adapt application code in response to schema changes.

\paragraph{Database evolution in CI/CD}
Database schema evolution also raises deployment concerns in continuous
integration and continuous delivery workflows. De Jong and Van
Deursen~\cite{dejong2015} studied schema evolution in the
context of continuous deployment and proposed support for applying SQL
schema changes without downtime while maintaining compatibility with
different application versions. More recently, Fluri et
al.~\cite{fluri2024} reviewed CI/CD practices for database
applications and proposed a generic pipeline validated in three
industrial settings. Their study notes that database migration is often
the part of database delivery that is most readily automated, whereas
practices such as automated testing and static code analysis are less
commonly integrated into database CI/CD workflows.

Widely used migration tools such as Flyway and Liquibase support the
versioning, tracking, and automated execution of database changes and
can be incorporated into CI/CD pipelines. Their primary role, however,
is to manage and deploy database migrations rather than to determine
which application-code constructs are affected by those changes.

\paragraph{Positioning of OrionFlow}
The approaches reviewed above address complementary aspects 
of schema–code evolution, including schema-change impact analysis, 
query and program adaptation, ORM-aware analysis, 
and coordinated schema–code transformation.
OrionFlow focuses primarily on schema-change impact analysis: 
its objective is to identify source-code constructs that may be affected 
by a proposed schema change, rather than to adapt them automatically.

OrionFlow shares this objective with SUITE~\cite{maule2008}, 
the approaches of Meurice et al.~\cite{meurice2016detecting}, 
DBridge~\cite{liang2025}, and EvolutionSaver~\cite{xie2021}. 
These works demonstrate the usefulness of schema-aware dependency analysis 
and persistence-aware program analysis for identifying affected application code. 
Rather than advancing the underlying program-analysis techniques, 
OrionFlow's main distinguishing characteristic lies in using explicit, 
platform-independent Orion SCOs defined over \uschema{} to drive 
the generation of persistence-specific CodeQL queries. For each supported SCO, 
the generated analyses identify potentially affected constructs in Java/Spring applications, 
including persistence mappings, declarations, accessors, repository methods, 
query expressions, and other code elements beyond explicit database-access sites. 
The generator architecture separates reusable language-level and framework-level analysis rules 
from persistence-specific logic, enabling common analysis support to be reused 
across different persistence technologies. The current implementation demonstrates 
this architecture for two technologies within the Java/Spring ecosystem 
but belonging to different database paradigms: JPA for relational databases 
and Spring Data MongoDB for document databases.

Other approaches, such as PRISM/PRISM++~\cite{curino2013}, MIGRATOR~\cite{wang2019}, 
Fink et al.~\cite{fink2020}, and DeBinelle~\cite{scherzinger2021}, address 
the adaptation or coordinated transformation of queries, database programs, 
or application code. In contrast, OrionFlow focuses on reporting potentially 
affected constructs and leaving the required adaptations to developers. 
It integrates the generated analyses into a GitHub Actions CI workflow, 
allowing developers to examine the reported impacts before accepting a proposed schema evolution. 
This use of CI complements previous work on safe database schema deployment 
and database-delivery pipelines~\cite{dejong2015, fluri2024} 
by incorporating schema-aware application-code 
impact detection before schema changes are accepted.
Once the change is accepted, the same Orion specification can drive 
the corresponding schema and data evolution, connecting code-impact analysis 
with the existing Orion evolution process.

Overall, OrionFlow combines platform-independent schema-change specifications, 
a modular architecture for generating persistence-specific CodeQL queries, 
and CI-based feedback on affected application-code constructs, providing 
a unified approach to code-impact analysis across the relational 
and document persistence technologies considered in this work.

Table~\ref{tab:related-work} summarizes the approaches discussed above in terms 
of their schema-change inputs, objectives, target scope, 
supported database paradigms, automatic adaptation capabilities, 
and CI integration. The \emph{Adapt.} column distinguishes full, partial, conditional, 
and no automatic adaptation support, while a dash in the \emph{CI} column 
indicates that explicit CI integration is not addressed.

\begin{table*}[!htb]
\centering
\footnotesize
\setlength{\tabcolsep}{3pt}
\caption{Comparison of representative approaches to schema--code and
schema--query co-evolution.}
\label{tab:related-work}

\begin{tabular}{lllllll}
\toprule
Approach &
\makecell[tl]{Change\\input} &
Purpose &
Target &
\makecell[tl]{DB\\scope} &
Adapt. &
CI \\
\midrule

Maule et al.~\cite{maule2008} &
Schema change &
Impact &
Source locations &
Rel. &
No &
-- \\

Meurice et al.~\cite{meurice2016detecting} &
Schema change &
\makecell[tl]{Impact/\\recommend.} &
Java/ORM code &
Rel. &
No &
-- \\

EvolutionSaver~\cite{xie2021} &
Migration file &
\makecell[tl]{Impact/\\repair} &
ORM code &
Rel. &
Partial &
-- \\

DBridge~\cite{liang2025} &
Column change &
Impact &
DB-access sites &
Rel. &
No &
-- \\

PRISM++~\cite{curino2013} &
SMOs/ICMOs &
Adaptation &
Queries/updates &
Rel. &
Yes &
-- \\

MIGRATOR~\cite{wang2019} &
\makecell[tl]{Source/target\\schemas} &
Synthesis &
DB programs &
Rel. &
Yes &
-- \\

Fink et al.~\cite{fink2020} &
Schema change &
\makecell[tl]{Query\\adaptation} &
Queries &
Polystore &
Cond. &
-- \\

DeBinelle~\cite{scherzinger2021} &
Semantic patch &
Co-evolution &
Schema/code &
Rel. &
Yes &
-- \\

\textbf{OrionFlow} &
\textbf{Orion SCO} &
\textbf{Impact} &
\makecell[tl]{\textbf{Source-code}\\\textbf{constructs}} &
\makecell[tl]{\textbf{Rel. +}\\\textbf{Document}} &
\textbf{No} &
\textbf{Yes} \\

\bottomrule
\end{tabular}
\end{table*}

\section{Derivation of Schema-Aware Code-Impact Rules}
\label{sec:code-impact}

This section shows how schema-aware code-impact rules 
can be derived from the Orion taxonomy of SCOs.
We first characterize the possible effects of SCOs 
on application code and then describe how abstract impact rules 
are derived for individual operations. These rules relate 
each SCO to the kinds of application-code constructs that may be affected, 
the corresponding impact class, and the action that may be required. 
The derivation is independent of any specific database platform 
or programming language; the resulting rules are instantiated 
for particular persistence technologies in a later section.

\subsection{Impact Classification}
\label{sec:impact-classes}

When a database schema evolves, the application code that accesses or
manipulates the data may be affected in different ways. Understanding
these effects is a prerequisite for reasoning about schema--code
co-evolution and for providing meaningful feedback to developers.

Following the four cases considered by Fink et al.~\cite{fink2020}
for query adaptation in polystores, we distinguish analogous situations
for application code affected by schema evolution.
In the first case~(S1), the code must be updated to remain
consistent with the evolved schema, but a systematic transformation
exists---for instance, when an entity type or feature is renamed,
references to its former name can be systematically replaced.
In the second case~(S2), the code refers to schema elements that no
longer exist and must therefore be rewritten or removed---for instance,
when an entity type or feature is deleted, no equivalent transformation
is available for the affected code constructs.
In the third case~(S3), the code remains syntactically valid but its
semantics may no longer be consistent with the evolved schema---for
instance, when an attribute is cast to a different type, code using that
attribute may require revision even though it remains syntactically
correct.
Finally, in the fourth case~(S4), no code changes are required because
the schema evolution does not affect the schema elements used by the
application.

\subsection{Derivation of Code-Impact Rules}
\label{sec:impact-derivation}

To derive code-impact rules for Orion SCOs, we consider both 
the semantics of each SCO and the way the affected schema elements 
may be represented, referenced, or accessed in application code. 
Although the concrete code constructs depend on the programming language, 
persistence technology, and data-access mechanisms, 
the derivation of the corresponding impact follows three steps:

\begin{enumerate}
    \item \textbf{Identification of potentially affected code constructs.}
    Based on the kind of schema element involved in the SCO, we identify
    the kinds of application-code constructs that may depend on it, such
    as schema declarations, data-access expressions, queries, or field
    accesses.

    \item \textbf{Classification of the impact.}
    For each kind of code construct identified in the previous step, we
    determine the expected effect of the SCO and classify it according to
    one of the situations S1--S4.

    \item \textbf{Determination of the required action.}
    The impact class determines what action, if any, is required 
    for each affected construct.
\end{enumerate}

Table~\ref{tab:impact-model} illustrates the derivation for
representative Orion SCOs. It is not intended to provide an exhaustive
mapping of the Orion taxonomy, but to show how an SCO can be related
to potentially affected application-code constructs and to the
corresponding developer action.

\begin{table*}[!htb]
\centering
\caption{Illustrative mapping from Orion SCOs to application-code impacts.}
\label{tab:impact-model}

\small
\begin{tabular}{
@{}
>{\raggedright\arraybackslash}p{0.08\textwidth}
>{\raggedright\arraybackslash}p{0.25\textwidth}
>{\raggedright\arraybackslash}p{0.62\textwidth}
@{}
}
\toprule
\textbf{Impact} &
\textbf{Representative SCOs} &
\textbf{Potentially affected code and required action} \\
\midrule

S1 &
Rename Entity, Rename Feature, Rename Relationship &
\textbf{Affected code:} References or accesses to the renamed schema
element.\newline
\textbf{Required action:} Update the affected code to use the new name.
\\[1.8ex]

S2 &
Delete Entity, Delete Feature, Delete Relationship &
\textbf{Affected code:} References or accesses to the removed schema
element.\newline
\textbf{Required action:} Remove or rewrite the affected code.
\\[1.8ex]

S3 &
Cast Attribute, Cast Reference &
\textbf{Affected code:} Code constructs whose semantics depend on the
previous type, such as type-dependent expressions, assignments,
method calls, or declarations.\newline
\textbf{Required action:} Review and adapt them where required.
\\[1.8ex]

S4 &
Any SCO with no dependent code construct &
\textbf{Affected code:} None.\newline
\textbf{Required action:} No code adaptation is required.
\\

\bottomrule
\end{tabular}
\end{table*}

The outcome of this derivation is a set of abstract code-impact rules
that relate Orion SCOs to the kinds of application-code constructs
that may be affected, their expected impact class, and the adaptation
or developer action that may be required. These abstract rules are
subsequently instantiated as technology-specific analysis rules for
generating the CodeQL analyses used by OrionFlow.


\section{OrionFlow Architecture and CI Workflows}
\label{sec:architecture-wfs}

This section presents OrionFlow, a code-impact analysis approach 
based on the rule derivation strategy introduced in the previous section.
OrionFlow connects Orion schema evolution with automatically generated
CodeQL analyses and integrates their execution and reporting into a
CI workflow. We first describe the overall architecture 
and the modular generation of CodeQL queries, and then
present the \textit{Code Impact Analysis} and \textit{Schema Versioning} workflows.

\subsection{OrionFlow Architecture}
\label{sec:architecture}

\begin{figure}[!ht]
  \centering
  \includegraphics[width=\linewidth]{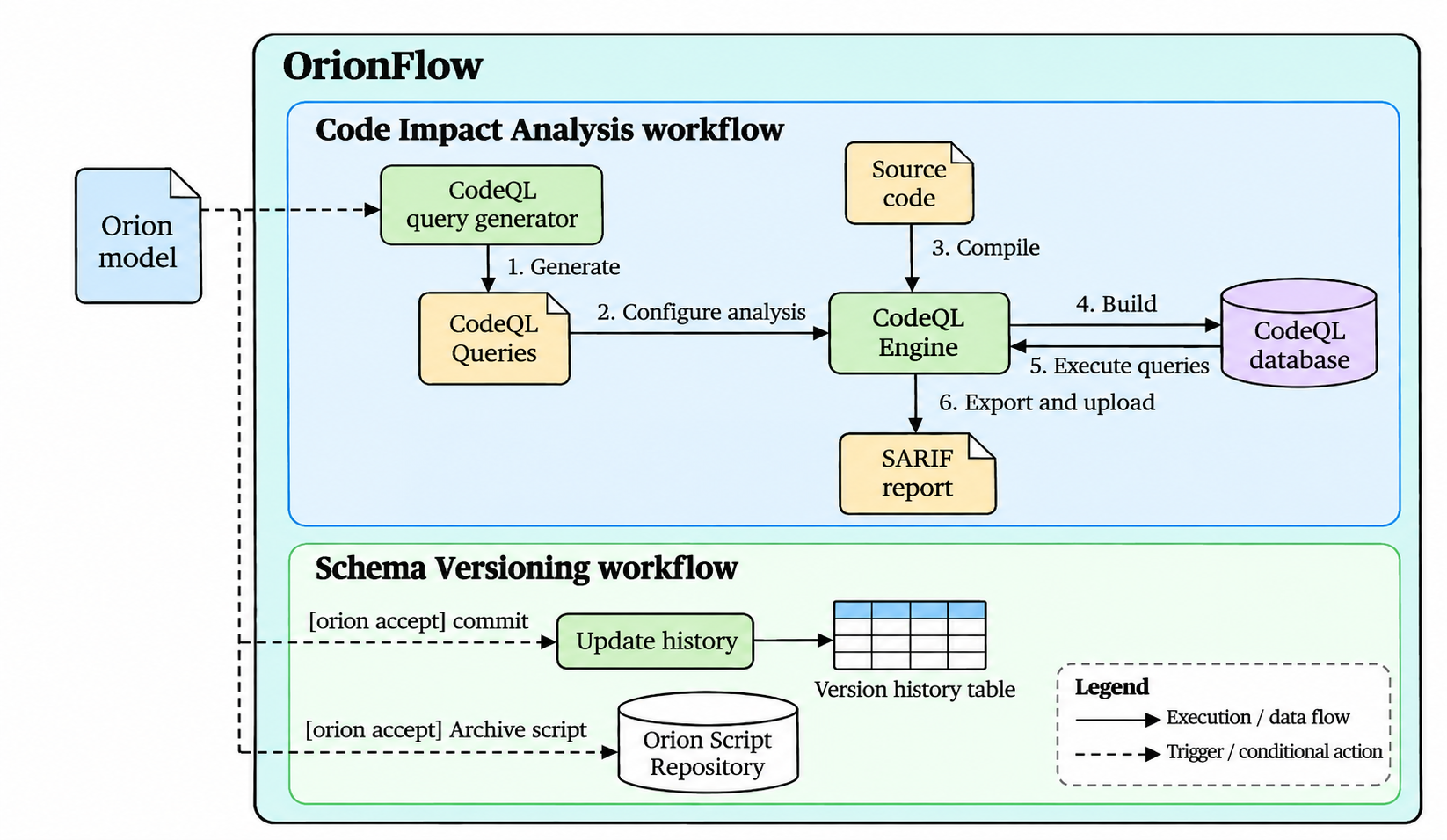}
   \caption{OrionFlow architecture and CI workflows.
    Numbered arrows indicate the main analysis steps and their inputs and outputs.}
  \label{fig:orionflow-arch}
\end{figure}

Figure~\ref{fig:orionflow-arch} shows the overall architecture
of OrionFlow, which builds on the Orion engine introduced in
Section~\ref{sec:background-orion}. This engine provides schema- and data-evolution
functionality by processing schema changes expressed as
Orion scripts over \uschema{} models.
OrionFlow extends this functionality with automated analysis of the application code 
potentially affected by those changes. 

It is organized into two complementary CI workflows
implemented using GitHub Actions:
\textit{Code Impact Analysis}, which incorporates the CodeQL
query generator and automates the detection and reporting
of affected source-code constructs,
and \textit{Schema Versioning}, which manages the
acceptance or rejection of proposed schema changes.

Within the \textit{Code Impact Analysis} workflow,
the CodeQL generator takes as input an Orion model
obtained from an Orion script and derives the queries
required to analyse the potential impact of its SCOs,
according to the selected persistence technology.
The CodeQL engine then executes these queries against
a CodeQL database built from the application source code.
The resulting findings are exported in SARIF format 
and made available to developers for reviewing the reported source-code 
locations before deciding whether to accept the proposed schema changes.

The \textit{Schema Versioning} workflow handles the developer's decision.
If the change is accepted, the corresponding Orion script
is incorporated into the schema-evolution history; otherwise, it is discarded.
Together, these workflows connect code-impact analysis with the management
of schema evolution, separating the detection and review of potential impacts
from the acceptance and versioning of schema changes.
Sections~\ref{sec:code-scanning-wf} and~\ref{sec:schema-versioning-wf}
provide more detailed descriptions of these workflows.

\subsection{Modular Generation of CodeQL Queries}
\label{sec:codeql-generation}

\begin{figure}[!ht]
  \centering
  \includegraphics[width=\linewidth]{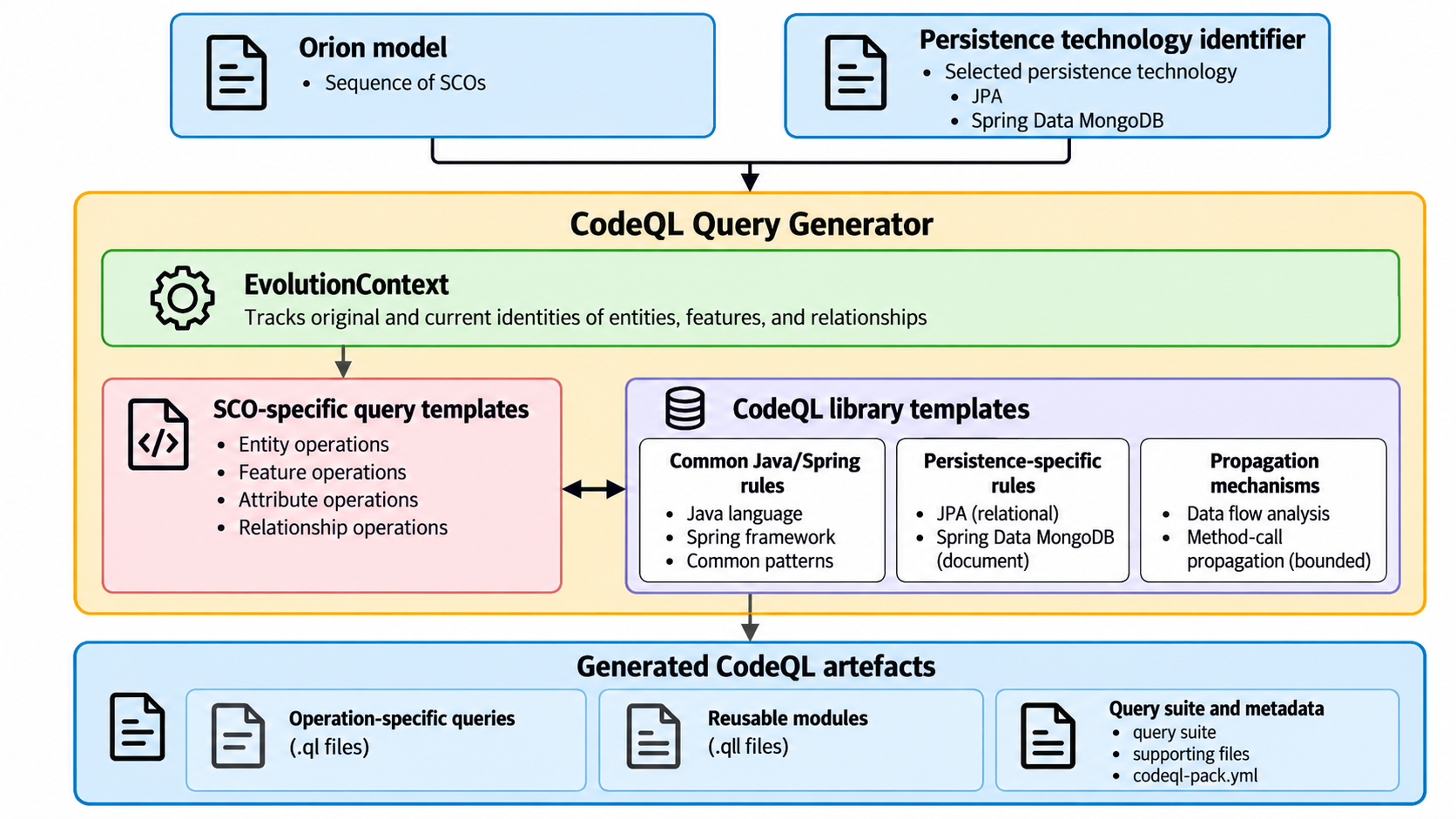}
  \caption{Internal organization of the CodeQL query generator and its generated artefacts.}
  \label{fig:codeql-generator}
\end{figure}

Figure~\ref{fig:codeql-generator} shows the main components of the CodeQL 
query generator.
The generator takes as input an Orion model
containing a sequence of SCOs and a label identifying the persistence
technology selected for the application under analysis. From these inputs,
it produces the CodeQL artefacts required to detect source-code constructs
potentially affected by the specified schema changes. 

The generator follows a modular design based on separation of concerns.
\textit{SCO-specific query templates} generate CodeQL queries
for individual SCOs, whereas \textit{CodeQL library templates}
generate CodeQL modules containing analysis predicates that can
be shared across multiple SCOs.
These predicates are organized into three groups:
language- and framework-level analysis
(for Java and common Spring constructs in the current implementation);
persistence-specific analysis (for JPA and Spring Data MongoDB);
and propagation mechanisms based on data flow and method calls,
selectively used for indirect-impact analysis.

The SCO-specific query templates are organized according to the kind of
\uschema{} element affected by an operation---entity types, features,
attributes, or relationships.
For each supported SCO, the generator instantiates the corresponding
template with the schema elements involved in the change to produce
one or more CodeQL queries.
These queries use predicates provided by the generated common
Java/Spring modules and, depending on the selected persistence
technology and the semantics of the SCO, by the appropriate
persistence-specific and propagation modules.

The SCOs contained in an Orion model are processed in their declared
order. This is relevant because an operation may refer to a schema
element that has already been renamed, moved, or otherwise transformed
by a preceding SCO. However, the CodeQL database represents the
application source code before the schema changes are applied. To
preserve the correspondence between both representations, the generator
maintains an internal \emph{EvolutionContext} that tracks the original
and current identities of entities, features, and relationships as the
sequence is processed. Before generating a query, this context is used
to resolve the schema elements referenced by the current SCO to the names
that must be searched for in the baseline application code.


Finally, the generator produces the \textit{query suite},
which groups the generated queries for joint execution,
and \textit{metadata files}
required for executing the generated queries.
Together with the queries and library modules, these artefacts
constitute the output of the CodeQL query generator.

\subsection{Code Impact Analysis Workflow}
\label{sec:code-scanning-wf}

\begin{figure}[!ht]
  \centering
  \includegraphics[width=\linewidth]{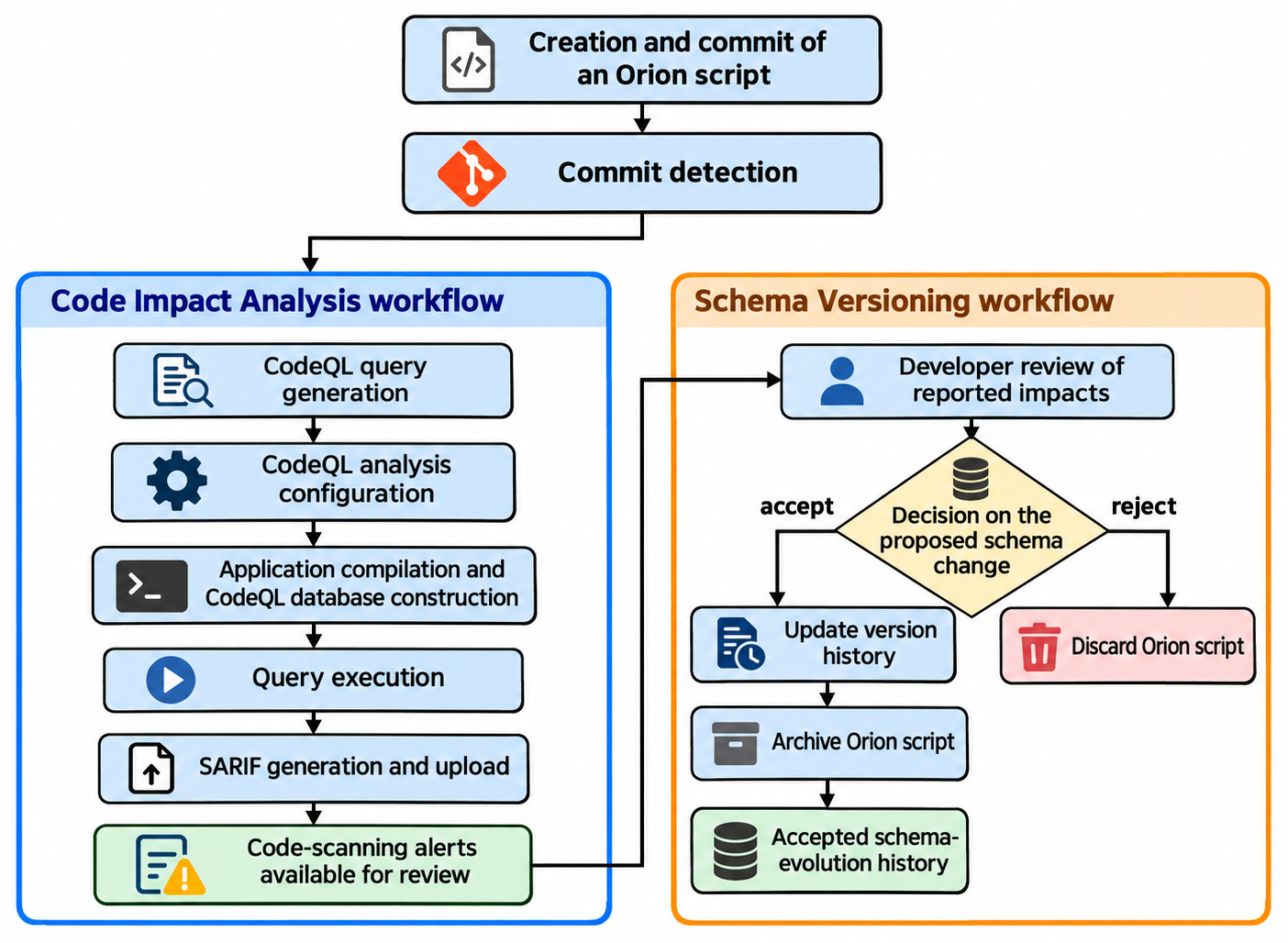}
  \caption{CI workflows implemented in OrionFlow:
   code impact analysis and alert publication (left),
   and schema versioning (right).}
  \label{fig:orionflow-ci}
\end{figure}

Figure~\ref{fig:orionflow-ci} complements the architectural view
in Figure~\ref{fig:orionflow-arch} by detailing the execution
sequence of the two CI workflows.
The \emph{Code Impact Analysis} workflow, shown on the left-hand side of
Figure~\ref{fig:orionflow-ci}, connects the CodeQL query generator described in
Section~\ref{sec:codeql-generation} with CodeQL's analysis
infrastructure and GitHub code scanning.

The workflow is triggered when a push introduces or modifies an Orion
script. In the current implementation, the workflow reads the triggering
commit message to identify the script to be analysed. If the referenced
\texttt{.orion} file cannot be found, the analysis is skipped. 
Otherwise, the script is parsed into an Orion model,
and the workflow proceeds as follows:

\begin{enumerate}


   \item \textit{Query generation.}
    The generator produces the CodeQL artefacts for the SCOs
    in the Orion model, as described in
    Section~\ref{sec:codeql-generation}.

    \item \textit{Analysis configuration.}
    CodeQL is initialized for the application under analysis and
     configured to execute the generated queries.
  
    \item \textit{Application compilation and CodeQL database construction.}
    The application is built using its configured build procedure.
    During this process, CodeQL extracts information from the source
    code to construct a database representing the baseline application
    code, before the proposed schema changes are applied.


    \item \textit{Query execution.}
    The generated queries are executed against the CodeQL database
    to identify potentially affected source-code constructs.


    \item \textit{Result publication.}
    CodeQL exports the findings in SARIF format and uploads them to
    GitHub's code-scanning infrastructure. Each finding is associated
    with the corresponding source-code location and identifies the
    schema change that motivated the analysis.

\end{enumerate}

\begin{figure}[t]
    \centering
    \includegraphics[width=\linewidth]
    {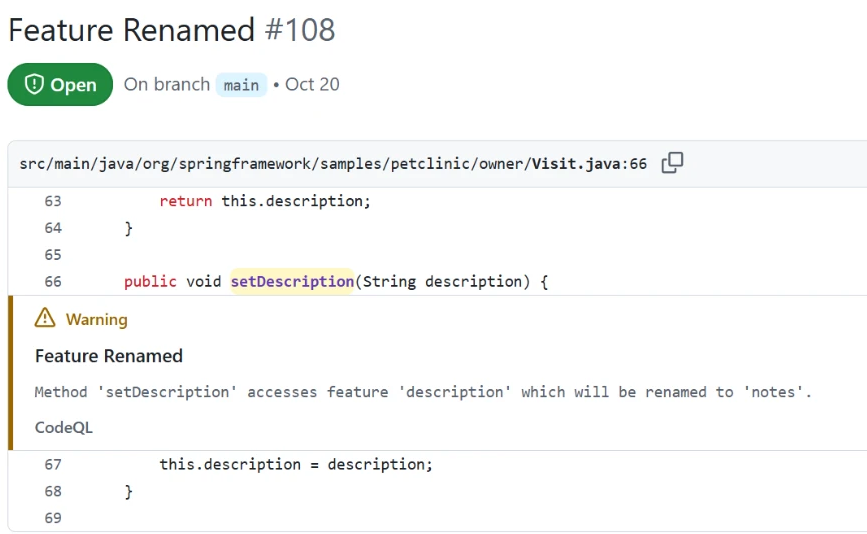}
    \caption{Example of an OrionFlow code-scanning alert.}
    \label{fig:orionflow-alert}
\end{figure}

Figure~\ref{fig:orionflow-alert} illustrates an example of an
OrionFlow alert published through GitHub code scanning.
The alert corresponds to a \texttt{RENAME FEATURE} operation
in the PetClinic application, which renames the
\texttt{description} feature to \texttt{notes}.
It identifies the \texttt{setDescription} method in
\texttt{Visit.java} as a potentially affected source-code
construct and provides a message explaining its
relationship to the proposed schema change.

\subsection{Schema Versioning Workflow}
\label{sec:schema-versioning-wf}


The \emph{Schema Versioning} workflow, shown on the right-hand side of
Figure~\ref{fig:orionflow-ci}, is triggered by an empty Git commit
expressing the developer's decision.
The workflow recognizes two commit-message conventions:
\texttt{orion(accept): script\_name, description} to accept a change,
and \texttt{orion(cancel): script\_name} to reject it. 

Upon triggering, the workflow proceeds as follows:

\begin{enumerate}

  \item \textit{Decision extraction.}
  The workflow parses the commit message to identify the Orion script,
  the requested action (\texttt{accept} or \texttt{cancel}), and, for
  accepted changes, the accompanying description.

  \item \textit{Accept path.}
  If the action is \texttt{accept}, the workflow increments the schema
  version counter, archives the Orion script under a versioned name
  following a Flyway-like convention~\cite{flyway}, and appends a new
  entry to the version history table. The recorded metadata include the
  schema version, archived script name, developer-provided description,
  timestamp, and commit identifier.

  \item \textit{Cancel path.}
  If the action is \texttt{cancel}, the proposed Orion script is removed
  from the repository and is not incorporated into the schema evolution
  history.

  \item \textit{Repository update.}
  The changes resulting from either decision are committed back to the
  repository automatically, keeping the archived scripts and version
  metadata synchronized with the developer's decision.

\end{enumerate}

Although rejected changes are not recorded in the schema-evolution
history, the developer's decision remains traceable through the
Git commit that triggered the workflow.


\section{Technology-Specific Instantiations}
\label{sec:tech-instantiations}

The strategy for deriving schema-aware code-impact rules introduced in
Section~\ref{sec:code-impact} is independent of any particular
programming language or persistence technology. 
Similarly, the modular architecture of the CodeQL query generator, 
described in Section~\ref{sec:codeql-generation}, separates common analysis logic 
from persistence-specific analysis rules.
The realization of this approach as CodeQL queries requires
identifying the concrete program constructs through which application
code represents and accesses schema elements.

In this work, OrionFlow is instantiated for Java/Spring applications
using two persistence technologies: JPA and Spring Data MongoDB.
Both instantiations share a common set of Java-level and Spring-level
analysis rules, while persistence-specific rules capture the constructs
through which each technology maps application elements to the stored
schema. This separation reflects the modular generation architecture
described in Section~\ref{sec:codeql-generation}.

Two aspects of the current implementation are worth noting,
as they apply to both instantiations. 
First, OrionFlow reports potentially affected source-code constructs
and their locations, without distinguishing whether they would become
invalid or remain valid but require review after the proposed schema
evolution. 
Second, purely additive SCOs, such as \texttt{ADD ENTITY} and
\texttt{ADD ATTR}, are not supported by the current implementation.
Although such operations generally do not invalidate existing references 
to schema elements, they may require new application code 
or persistence mappings and, in some cases, affect existing behaviour. 
Detecting these effects would require additional analysis rules 
beyond the current focus on dependencies involving modified or removed schema elements.

In this section, we first describe the analysis rules shared 
by both instantiations and then present the JPA 
and Spring Data MongoDB realizations separately.
For each persistence technology, we identify the main code constructs
through which Orion SCOs may affect application code and explain how
the corresponding persistence-specific rules complement the common
Java/Spring analysis.

\subsection{Common Java/Spring Analysis}
\label{sec:java-spring-common}

Since both instantiations target Java/Spring applications, a substantial
part of the code-impact analysis is independent of the persistence
technology. OrionFlow therefore provides a common set of rules for
identifying Java constructs that may depend on schema elements,
as shown in Figure~\ref{fig:codeql-generator}. These
rules cover, among others, entity-type references and object
construction, field declarations and accesses, accessor methods and
their call sites, and expressions whose validity or behaviour depends
on the type of an affected field or reference.

The common layer also captures selected Spring conventions that are
independent of the persistence technology. In particular, it identifies
Spring Data repository bindings to affected domain types and property
names used through supported Spring validation APIs. These rules allow
the SCO-specific queries to relate schema elements to application-level
constructs before persistence-specific semantics are considered.

Some impacts cannot be identified solely through direct structural references. 
For the SCOs that require it, the common analysis is therefore complemented 
with targeted impact-propagation mechanisms. 
For example, when a feature is deleted, local data-flow analysis can identify 
a value read from the affected field, assigned to a local variable, 
and subsequently passed to a method call. 
Bounded method-call propagation can also identify callers that consume 
the result of a method accessing that field. 
These mechanisms are enabled selectively according to the semantics 
of the SCO rather than being applied as unrestricted 
whole-program propagation.

The JPA and Spring Data MongoDB instantiations extend this common layer
with rules that identify how schema elements are represented in the
corresponding persistence technology. The following subsections describe
these persistence-specific constructs and the SCOs for which they are
analysed.

\subsection{JPA Instantiation}
\label{sec:jpa-instantiation}

We consider relational databases accessed through the
Java Persistence API (JPA). This object--relational mapping
layer is widely used in enterprise applications, with
Hibernate as one of its implementations.

In this setting, entity types and attributes in the \uschema{} model
typically correspond to relational tables and columns, respectively,
while references represent foreign-key relationships between entities.
Associative tables representing many-to-many
relationships can be modelled as relationship types.
In Java/JPA, these schema elements are represented through persistent
classes, fields or properties, and mapping annotations such as
\texttt{@Entity}, \texttt{@Table}, and \texttt{@Column}.
References are expressed through association mappings, including
\texttt{@ManyToOne}, \texttt{@OneToOne}, and \texttt{@JoinColumn},
while associative tables may be mapped through \texttt{@ManyToMany}
and \texttt{@JoinTable}, or represented as separate entity classes.
Where applicable, embedded components can be represented using
\texttt{@Embeddable} and \texttt{@Embedded}.

\paragraph{Code elements to analyse}
The impact of an Orion SCO is assessed
over three main kinds of JPA-specific constructs:
(i)~persistent domain-model declarations and mapping metadata expressed
through JPA annotations;
(ii)~statically declared JPQL queries, including JPA named queries and
Spring Data JPA \texttt{@Query} annotations; and
(iii)~programmatic JPA query invocations, such as
\texttt{EntityManager.createQuery} and
\texttt{createNamedQuery}.
These constructs complement the Java/Spring elements analysed by the
common rules described in Section~\ref{sec:java-spring-common}.
The current implementation analyses statically available JPQL
expressions; dynamically constructed query strings and native SQL are
outside its current coverage.

Table~\ref{tab:orion2codeql-jpa} summarizes how the Orion SCOs
supported by the current implementation are mapped to code-level
impacts in the JPA instantiation. For each operation, the table
distinguishes: (i)~the action that may be required on the application
code; and (ii)~the JPA-specific constructs analysed by OrionFlow to
identify the affected source-code locations. 
The last column focuses on JPA-specific constructs, while
the common Java/Spring analysis is described separately in
Section~\ref{sec:java-spring-common}.

\begin{table}[!ht]
  \centering
  \scriptsize
  \setlength{\tabcolsep}{3pt}
  \renewcommand{\arraystretch}{1.08}

  \caption{Mapping between Orion SCOs, actions on code,
           and JPA-specific constructs analysed with CodeQL.}
  \label{tab:orion2codeql-jpa}

  \begin{tabular}{
      p{0.16\textwidth}
      p{0.30\textwidth}
      p{0.49\textwidth}}
    \toprule
    \multicolumn{1}{c}{\bfseries Orion SCO} &
    \multicolumn{1}{c}{\bfseries Actions on code} &
    \multicolumn{1}{c}{\bfseries JPA-specific constructs analysed} \\
    \midrule

    \multicolumn{3}{l}{\bfseries Entity Type Operations} \\
    \midrule

    {\bfseries Rename $E$} &
      Detect access and references to $E$. Update $E.name$ with the
      new name. &
      On explicit logical entity mappings and on statically available
      JPQL references to $E$ in named queries, Spring Data JPA
      \texttt{@Query} annotations, and \texttt{EntityManager}
      queries. \\

    {\bfseries Delete $E$} &
      Detect and remove or rewrite access and references to $E$. &
      On JPA entity and association mappings and on statically
      available JPQL references to $E$ in named queries,
      \texttt{@Query} annotations, and \texttt{EntityManager}
      queries. \\

    {\bfseries Split $E$} &
      Detect access and references to $E$. Adapt them to the resulting
      entity types as appropriate. &
      On the JPA mappings and query references associated with $E$,
      using the source-side analysis applied to entity deletion. \\

    \midrule
    \multicolumn{3}{l}{\bfseries Feature Operations} \\
    \multicolumn{3}{l}{\bfseries (Attribute, Reference, and Aggregate)} \\
    \midrule

    {\bfseries Rename $E.f$} &
      Detect access and references to $E.f$. Update $E.f.name$ with
      the new name. &
      On persistent-property and association metadata referring to
      $E.f$, and on statically available JPQL references to the
      feature. \\

    {\bfseries Delete $E.f$} &
      Detect and remove or rewrite access and references to $E.f$. &
      On persistent-property and association metadata referring to
      $E.f$, and on statically available JPQL references to the
      feature. \\

    {\bfseries Move $E_1.f$ to $E_2.f$} &
      Detect access and references to $E_1.f$. Update them to use
      $E_2.f$. &
      On source-side persistent-property and association metadata and
      JPQL references associated with $E_1.f$. \\

    \midrule
    \multicolumn{3}{l}{\bfseries Attribute Operations} \\
    \midrule

    {\bfseries Cast $E.attr$} &
      Detect access and uses of $E.attr$. Update $E.attr.type$ to the
      new type and adapt type-dependent uses. &
      The affected persistent attribute is identified through its JPA
      entity mapping; type-dependent impacts are mainly detected by
      the common Java and data-flow analysis. \\

    {\bfseries Promote $E.attr$} &
      Detect uses of $E.attr$ and identifier-related code. Update
      $E.attr.key$ to \texttt{true} and adapt the entity key mapping. &
      On identifier mappings involving \texttt{@Id},
      \texttt{@EmbeddedId}, and \texttt{@GeneratedValue}, and on JPA
      queries and mappings affected by the resulting identifier
      structure. \\

    \midrule
    \multicolumn{3}{l}{\bfseries Reference Operations} \\
    \midrule

    {\bfseries Cast $E.ref$} &
      Detect access and references to $E.ref$. Update $E.ref.type$ to
      the new type and adapt type-dependent uses. &
      On JPA association and reference mappings for $E.ref$, including
      join-column and join-table metadata, and on identifier metadata
      of the referenced entity when affected by the type change. \\

    \midrule
    \multicolumn{3}{l}{\bfseries Relationship Operations} \\
    \midrule

    {\bfseries Rename $R$} &
      Detect access and references to $R$. Update $R.name$ with the
      new name. &
      On JPA mapping metadata that represents the physical relationship
      name, including \texttt{@JoinTable} and join-column metadata. \\

    {\bfseries Delete $R$} &
      Detect and remove or rewrite access and references to $R$. &
      On relationship fields and association mappings, related-side
      \texttt{mappedBy} declarations, and statically available JPQL
      queries involving $R$. \\

    \bottomrule
  \end{tabular}
\end{table}

To illustrate how the common Java/Spring analysis and the JPA-specific 
rules complement each other, the following examples use the simplified 
persistent entity shown in Listing~\ref{lst:code-jpa}, 
taken from the \texttt{Bookstore} example. The listing shows 
how schema elements are represented through Java declarations, 
JPA mapping metadata, and JPQL expressions.

\begin{lstlisting}[
    basicstyle=\ttfamily\small,
    language=java,
    caption={Example of a JPA entity with persistence mappings and a named query.},
    label={lst:code-jpa}]
@Entity(name = "Order")
@Table(name = "orders")
@NamedQuery(name = "Order.findByStatus",
            query = "SELECT o FROM Order o "
                     + "WHERE o.status = :status")
public class Order {
    @Id
    private Long id;
    @ManyToOne
    @JoinColumn(name = "user_id")
    private User user;
    @Column(name = "status")
    private String status;
}
\end{lstlisting}
\par\normalcolor\normalsize

\paragraph{Example of entity-type impacts}
Consider the SCO
\texttt{RENAME ENTITY Order TO Purchase}. At the common Java level,
the generated query identifies the entity declaration, explicit
constructors, resolved type references, and object-construction sites
that depend on \texttt{Order}. The JPA-specific rules additionally
identify persistence constructs that use the logical entity name, such
as the explicit \texttt{@Entity} name and JPQL expressions referring
to \texttt{Order}. In Listing~\ref{lst:code-jpa}, the named query must
therefore be adapted together with the affected Java references.

Importantly, renaming a logical entity does not necessarily imply
renaming its explicitly mapped physical table. For example, the table
name \texttt{orders} in Listing~\ref{lst:code-jpa} may remain unchanged
when the Java/JPA entity is renamed. OrionFlow therefore analyses
logical entity references separately from explicitly mapped physical
table names.

\paragraph{Example of feature-level impacts}
For a feature-level operation such as
\texttt{DELETE Order::status}, the common analysis identifies the
field, its accessors, and Java uses bound to that field. The JPA-specific
rules complement these findings by inspecting mapping metadata and
statically available JPQL expressions that refer to the
\texttt{status} property. In Listing~\ref{lst:code-jpa}, this includes
the persistent field mapping and the occurrence of
\texttt{o.status} in the named query. This persistence-specific
analysis is particularly relevant for query expressions because their
schema dependencies cannot be recovered solely through ordinary Java
symbol resolution.

\paragraph{Type and relationship impacts}
Type-changing SCOs rely more heavily on the common Java analysis.
For \texttt{CAST ATTRIBUTE} and \texttt{CAST REFERENCE}, OrionFlow
examines declarations and uses that depend on the previous type and
applies the targeted data-flow mechanisms described in
Section~\ref{sec:java-spring-common}. JPA-specific rules complement
this analysis with persistent mapping information, particularly for
references whose association or identifier metadata may also require
adaptation. Relationship operations, in contrast, depend more directly
on JPA mapping metadata such as join tables, join columns, and
\texttt{mappedBy} declarations.

\subsection{Spring Data MongoDB Instantiation}
\label{sec:mongo-instantiation}

The second persistence-specific instantiation considers document
databases accessed from Java/Spring applications through Spring Data
MongoDB. This instantiation complements the relational case presented
above and illustrates how the same approach can be
applied to a different database paradigm. At the same time, because
both instantiations target Java/Spring applications, they reuse the
common analysis described in Section~\ref{sec:java-spring-common}.

In the document model, root entity types in the \uschema{} model
typically correspond to document types stored in collections,
attributes to document fields, and aggregates to instances
of non-root entity types, represented as individual embedded documents
or arrays of embedded documents. References establish links to
separately stored documents, typically belonging to different collections. 
Spring Data MongoDB represents these elements through Java domain
classes and mapping metadata, while repository and query APIs
introduce additional schema-dependent constructs in the application
code. Relationship types are not considered in this instantiation,
since they are used in \uschema{} to model graph edges or
relational associative tables.

\paragraph{Code elements to analyse}
The impact of an Orion SCO is assessed
over three main kinds of MongoDB-specific constructs:
(i)~document and property mapping metadata expressed through Spring Data
MongoDB annotations;
(ii)~statically available MongoDB query documents, including
repository \texttt{@Query} annotations; and
(iii)~programmatic persistence operations in which collection or property
names are explicitly supplied, including \texttt{MongoOperations},
\texttt{Criteria}, \texttt{Update}, and aggregation APIs.
These constructs complement the Java/Spring elements analysed by the
common rules described in Section~\ref{sec:java-spring-common}.
The current implementation analyses statically available query
documents and supported field-name APIs; dynamically constructed query
text is outside its current coverage.
Table~\ref{tab:orion2codeql-mongo} presents the corresponding
mapping for Spring Data MongoDB, following the same structure
as Table~\ref{tab:orion2codeql-jpa}.
Its last column focuses on MongoDB-specific constructs.


\begin{table}[!ht]
  \centering
  \scriptsize
  \setlength{\tabcolsep}{3pt}
  \renewcommand{\arraystretch}{1.08}

  \caption{Mapping between Orion SCOs, actions on code,
           and Spring Data MongoDB-specific constructs analysed with CodeQL.}
  \label{tab:orion2codeql-mongo}

  \begin{tabular}{
      p{0.16\textwidth}
      p{0.30\textwidth}
      p{0.49\textwidth}}
    \toprule
    \multicolumn{1}{c}{\bfseries Orion SCO} &
    \multicolumn{1}{c}{\bfseries Actions on code} &
    \multicolumn{1}{c}{\bfseries Spring Data MongoDB-specific constructs analysed} \\
    \midrule

    \multicolumn{3}{l}{\bfseries Entity Type Operations} \\
    \midrule

    {\bfseries Rename $E$} &
  Detect access and references to $E$. Update $E.name$ with the
  new name. &
  On document mappings, explicit collection-name references,
  statically available MongoDB query documents, including Spring Data
  MongoDB \texttt{@Query} annotations, and \texttt{MongoOperations}
  calls referring to $E$. \\

    {\bfseries Delete $E$} &
  Detect and remove or rewrite access and references to $E$. &
  On the same MongoDB-specific constructs as for
  \texttt{RENAME ENTITY}. \\

    {\bfseries Split $E$} &
  Detect access and references to $E$. Adapt them to the resulting
  entity types as appropriate. &
  On the same source-side MongoDB-specific constructs as for entity
  deletion, applied to the original entity $E$. \\

    \midrule
    \multicolumn{3}{l}{\bfseries Feature Operations} \\
    \multicolumn{3}{l}{\bfseries (Attribute, Reference, and Aggregate)} \\
    \midrule

    {\bfseries Rename $E.f$} &
      Detect access and references to $E.f$. Update $E.f.name$ with
      the new name. &
      On stored-property metadata such as \texttt{@Field} and index
      definitions, MongoDB query documents, and supported
      property-name APIs such as \texttt{Criteria}, \texttt{Update},
      and aggregation operations. \\

    {\bfseries Delete $E.f$} &
      Detect and remove or rewrite access and references to $E.f$. &
      On stored-property metadata, MongoDB query documents, and
      supported property-name APIs referring to $E.f$. \\

    {\bfseries Move $E_1.f$ to $E_2.f$} &
      Detect access and references to $E_1.f$. Update them to use
      $E_2.f$. &
      On source-side MongoDB property metadata, query documents, and
      property-name APIs associated with $E_1.f$. \\

    \midrule
    \multicolumn{3}{l}{\bfseries Attribute Operations} \\
    \midrule

    {\bfseries Cast $E.attr$} &
      Detect access and uses of $E.attr$. Update $E.attr.type$ to the
      new type and adapt type-dependent uses. &
      On MongoDB APIs that explicitly refer to $E.attr$ by property
      name; type-dependent impacts are mainly detected by the common
      Java and data-flow analysis. \\

    {\bfseries Promote $E.attr$} &
      Detect uses of $E.attr$ and identifier-related code. Update
      $E.attr.key$ to \texttt{true} and adapt the entity key mapping. &
      On identifier mappings expressed through \texttt{@Id} and
      \texttt{@MongoId}. \\

    \midrule
    \multicolumn{3}{l}{\bfseries Reference Operations} \\
    \midrule

    {\bfseries Cast $E.ref$} &
      Detect access and references to $E.ref$. Update $E.ref.type$ to
      the new type and adapt type-dependent uses. &
      On MongoDB reference mappings for $E.ref$, including
      \texttt{@DBRef} and \texttt{@DocumentReference}, and on
      identifier metadata of the referenced entity when affected by
      the type change. \\

    \bottomrule
  \end{tabular}
\end{table}

Aggregate features are also covered by the generic feature operations
(\texttt{RENAME}, \texttt{DELETE}, and \texttt{MOVE}) shown in the
table. Therefore, they do not require a separate group of
aggregate-specific rows in this instantiation.

To illustrate how the common Java/Spring analysis and the
MongoDB-specific rules complement each other, the following examples
use the simplified Spring Data MongoDB entity shown in
Listing~\ref{lst:code-mongo}, taken from the \texttt{Bookstore} example.
The listing shows how schema elements are represented through
Java declarations, persistence mappings, and MongoDB query documents.

\begin{lstlisting}[
     language=java, 
     caption= {Example of a Spring Data MongoDB document class with persistence mappings.},
     label={lst:code-mongo}]
@Document(collection = "orders")
public class Order {
    @Id
    private String id;
    @DocumentReference
    private User user;
    @Field("status")
    private String status;
}
public interface OrderRepository
        extends MongoRepository<Order, String> {
    @Query("{ 'status' : ?0 }")
    List<Order> findByStatus(String status);
}
\end{lstlisting}
\par\normalcolor\normalsize

\paragraph{Example of entity-type impacts}
Consider again the SCO \texttt{RENAME ENTITY Order TO Purchase}.
The common Java/Spring analysis identifies the same kinds of impacts
as in the JPA instantiation. 
The MongoDB-specific rules additionally identify explicit
collection-name uses in supported persistence operations and
statically available MongoDB query expressions.

As in the JPA case, the Java entity type name and its explicitly
mapped collection name do not need to match. Thus, renaming the
Java entity does not necessarily require changing an explicitly
configured collection name such as \texttt{orders}.
OrionFlow distinguishes these representations when identifying
potentially affected code constructs.

\paragraph{Example of feature-level impacts}
For an SCO such as \texttt{DELETE Order::status}, the common
analysis identifies the Java field, its accessors, and dependent Java
uses. The MongoDB-specific rules additionally inspect stored-property
metadata, query documents, and supported APIs whose arguments identify
the affected property. In Listing~\ref{lst:code-mongo}, both the
\texttt{@Field} mapping and the property name occurring in
\texttt{@Query} represent persistence-level dependencies on
\texttt{status}.

The same principle applies to programmatic queries. Property names
passed to supported \texttt{Criteria}, \texttt{Update}, sorting, or
aggregation operations are analysed in the context of the persistent
entity to avoid treating unrelated occurrences of the same string as
schema references.

\paragraph{Type and reference impacts}
As in the JPA instantiation, \texttt{CAST ATTRIBUTE} and
\texttt{CAST REFERENCE} rely primarily on the common Java analysis to
identify declarations and uses that depend on the previous type,
including the targeted data-flow mechanisms described in
Section~\ref{sec:java-spring-common}. Spring Data MongoDB-specific
rules complement this analysis when affected properties are referenced
through persistence APIs or when references are represented explicitly
through \texttt{@DBRef} or \texttt{@DocumentReference} mappings.
Identifier-related operations additionally consider
\texttt{@Id} and \texttt{@MongoId}.


\section{Evaluation}
\label{sec:evaluation}

This section evaluates OrionFlow on real-world Java/Spring
applications using either JPA or Spring Data MongoDB.
Following initial unit and integration testing, exploratory
experiments using
PetClinic\footnote{\url{https://github.com/spring-projects/spring-petclinic}}
and
StudAdvice\footnote{\url{https://github.com/studadvice/studadvice-back}}
revealed limitations in execution cost and impact coverage,
motivating refinements to the JPA and Spring Data MongoDB
analyses, respectively.
After completing these refinements, the OrionFlow
implementation was frozen and evaluated, without further
modifications, on four applications:
PetClinic and
OpenMRS\footnote{\url{https://github.com/openmrs/openmrs-core}}
for JPA, and StudAdvice and
DZHW\footnote{\url{https://github.com/dzhw/metadatamanagement}}
for Spring Data MongoDB.
The results for OpenMRS and DZHW provide the primary
evidence for assessing effectiveness, since these
applications were not used to refine the detector.

The evaluation is organized around the following research questions:

\paragraph{RQ1 (Effectiveness)}
How effectively does OrionFlow identify source-code constructs affected
by database schema changes?

\paragraph{RQ2 (Applicability)}
How does OrionFlow perform across different applications, persistence
technologies, and schema change operations?

\paragraph{RQ3 (Execution cost)}
What is the execution cost of OrionFlow, and is it compatible with its
use in a continuous-integration workflow?

\vspace{0.5\baselineskip}


Prior approaches are not used as quantitative baselines because they
differ in the schema changes considered, the supported technology
stacks, and, importantly, the unit in which code impact is reported.
Instead, we evaluate OrionFlow directly against a manually 
established ground truth of affected source-code constructs, while
Section~\ref{sec:related-work} provides a capability-based comparison
with previous approaches.

The remainder of this section describes the experimental design
and evaluation protocol, presents the effectiveness results across
the evaluated applications and schema change operations,
examines the main sources of errors, assesses the execution
cost of the approach, and discusses threats to validity.

\subsection{Experimental Design}
\label{sec:experimental-design}

Before freezing the implementation, PetClinic and StudAdvice
were used to refine the JPA and Spring Data MongoDB analyses,
respectively. OpenMRS, a substantially larger JPA application,
was also used for exploratory checks, particularly concerning
execution cost.

The final experimental campaign comprises 28 schema-change
cases, all executed with the frozen OrionFlow implementation:
13 cases on PetClinic and StudAdvice, and 15 on OpenMRS
and DZHW. Across the four applications, the ground truth
comprises 765 impacted source-code constructs, including
656 from OpenMRS and DZHW.
Table~\ref{tab:evaluation-subjects} characterizes the four
applications in terms of persistence technology, Java code size,
and the numbers of experimental cases and ground-truth constructs.

\begin{table*}[t]
\centering
\small
\setlength{\tabcolsep}{4pt}
\renewcommand{\arraystretch}{1.05}
\caption{Applications used in the empirical evaluation.}
\label{tab:evaluation-subjects}

\begin{tabular}{@{}
p{2.2cm}
p{2.7cm}
p{2.5cm}
r
r
r
@{}}
\toprule
\textbf{Application} &
\textbf{Technology} &
\textbf{Java LOC} &
\textbf{Cases} &
\textbf{GT} \\
\midrule

PetClinic &
JPA &
921 & 7 & 46 \\[2pt]

StudAdvice &
Spring Data\newline MongoDB &
1,970 & 6 & 63 \\[2pt]

OpenMRS &
JPA &
76,628 & 10 & 482 \\[2pt]

DZHW &
Spring Data\newline MongoDB &
30,259 & 5 & 174 \\

\bottomrule
\end{tabular}

\vspace{2pt}
\parbox{\textwidth}{\footnotesize\emph{Note:} Java LOC were measured using cloc on the fixed repository revisions, excluding comments, blank lines, and test code. For OpenMRS, the evaluation scope was restricted to \texttt{api/src/main/java}; findings outside this scope were excluded from the effectiveness measurements.}
\end{table*}

\subsubsection{Experimental Cases}
\label{sec:evaluation-cases}

Each experimental case specifies a single Orion SCO over the
baseline schema of one application and evaluates the
corresponding generated CodeQL queries against the
application's source code before any schema-driven code adaptation.
Having only one SCO per case makes it possible to attribute findings, false
positives, and false negatives to a particular kind of SCO,
without interference from other operations. The selected cases
cover entity, feature, attribute, reference, and relationship
operations supported by the current implementation. Not every SCO is
instantiated on every application; case selection depends on the schema
constructs available in each application and on the operations supported by
the corresponding persistence instantiation.

Beyond the SCO types represented, the evaluation covers a variety 
of schema--code dependency patterns.
Across the four applications, the ground truth includes 
affected constructs involving entity or document declarations, 
persistent properties, constructors and accessors, 
repository operations, queries or field references, 
relationships, and downstream consumers. 
The evaluated cases also involve persistence-specific mechanisms,
as discussed in Tables~\ref{tab:orion2codeql-jpa}
and~\ref{tab:orion2codeql-mongo}:
the JPA applications include entity mappings, DAO operations, 
and dependencies through services and validators, 
whereas the Spring Data MongoDB applications 
exercise document references, MongoRepository 
and MongoTemplate operations, field-based queries, 
and nested document paths. This diversity enables 
the evaluation of both direct persistence dependencies 
and indirect impacts on application code, although 
it does not imply exhaustive coverage of the persistence 
patterns supported by these frameworks.

Sequential processing of multiple SCOs was validated separately
from the effectiveness evaluation. Unit and integration tests
exercise the \texttt{EvolutionContext} across chained operations
and verify that schema elements referenced by later SCOs are
resolved to their original identities in the unchanged
application code. This behaviour was additionally validated end to end on
PetClinic and StudAdvice, using scripts containing six SCOs
each. These scripts included dependent operations in which
entity types or features were renamed and subsequently
referenced by later operations, including further renaming,
type changes, and deletion. In both applications, all
generated queries compiled and executed successfully,
and references to renamed schema elements were correctly
resolved against the unchanged application baseline.
These multi-SCO runs provide functional validation of
sequential processing and are not included in the precision,
recall, and F1 measurements reported for the single-SCO
experimental cases.

\subsubsection{Ground Truth and Evaluation Metrics}
\label{sec:evaluation-ground-truth}

For each experimental case, the ground truth was constructed through
systematic inspection of the application's source code, assisted by
GPT-5.6, which was used to identify candidate source-code constructs
potentially affected by the corresponding SCO.
The inclusion of each candidate was then
decided through manual review and validation by the authors
for each persistence technology.
Constructs reached only through indirect dependency propagation
were excluded when manual inspection found no specific
impact attributable to the SCO.
Each ground-truth entry records
the source file and location, the affected construct, the expected
impact, and the corresponding impact class introduced in
Section~\ref{sec:impact-classes}. 
The adjudicated ground-truth records are available in the
replication package\footnote{
\url{https://github.com/modelum/orionflow-evaluation/tree/main/ground-truth}}.
These constructs include, for
example, declarations, accessor methods and call sites, persistence
mappings, and query or property references.


The unit of evaluation is an impacted source-code construct rather than
an individual CodeQL alert. A single SCO may generate multiple CodeQL
alerts, some of which may refer to the same source-code construct.
In such cases, these alerts are counted as a single finding.
Each finding is then matched against the ground-truth
constructs for the corresponding SCO.
A matched construct is counted as a true positive (TP), an expected
construct for which no finding is produced as a false negative (FN),
and a finding that does not match a ground-truth construct
as a false positive (FP).

Effectiveness is assessed using precision, recall, and F1, computed
from TP, FP, and FN in the standard way. Aggregate results are obtained
by summing TP, FP, and FN over the corresponding cases before computing
the metrics.

For the primary effectiveness evaluation on OpenMRS
and DZHW, the ground-truth sets and source-code
scopes were established before executing the detector.
These ground-truth sets contain 482 and 174 impacted constructs, 
respectively, and were not subsequently
modified in response to the detector's findings.

\subsubsection{Execution Environment and Reproducibility}
\label{sec:evaluation-environment}

The OrionFlow generator is implemented in Xtend~2.25.0 and built with
Maven under JDK~11. 
The frozen implementation used for the final
experimental campaign corresponds to Git commit
\texttt{8e5d939d45f2} in the OrionFlow prototype
repository\footnote{
\url{https://github.com/modelum/Orionflow}}.
Generated queries were executed with CodeQL CLI~2.27.2,
\texttt{codeql/java-all}~9.3.2, and
\texttt{codeql/dataflow}~2.1.15.
The experimental workflows were executed through GitHub Actions
on GitHub-hosted Ubuntu 24.04 LTS runners.

The generator was tested using 31 unit tests and
4 integration tests. These tests cover persistence-technology
configuration, tracking of schema elements across chained SCOs,
and the generation and composition of CodeQL queries and modules,
including data-flow and call-graph rules. All 35 tests passed.

In addition to the automated tests, the generated CodeQL
queries were tested using a set of Java source files
specifically designed to exercise schema--code dependencies.
A set of 16 Orion SCOs was processed under three persistence
configurations (JPA, Spring Data MongoDB, and both),
yielding 48 generated queries. All 48 queries compiled
and executed successfully, and their results were checked
against predefined expectations.
This validation is separate from the
application-level effectiveness evaluation reported in
this section.

For each of the 28 experimental cases, the CI
workflow generated the CodeQL queries from the corresponding
Orion script, analysed the corresponding application's
source code, and retained the resulting SARIF output.
The resulting findings were subsequently compared with
the corresponding ground truth following the procedure
described in Section~\ref{sec:evaluation-ground-truth}.

For each application, all experimental cases analysed
the same fixed source-code version within a
predefined source-code scope.
The application revisions, Orion and
Athena inputs, generated queries, CI workflows, raw SARIF results,
ground-truth data, and derived measurements are retained in the
replication package\footnote{\url{https://github.com/modelum/orionflow-evaluation}}.

\subsection{Effectiveness and Applicability Results}
\label{sec:effectiveness-results}


Table~\ref{tab:effectiveness-results} presents the effectiveness
results for the four evaluated applications.

\begin{table*}[!htb]
\centering
\footnotesize
\setlength{\tabcolsep}{3pt}
\caption{Effectiveness results across the four evaluated applications.}
\label{tab:effectiveness-results}

\begin{tabular}{@{}lrrrrrrr@{}}
\toprule
&
\multicolumn{3}{c}{\textbf{Complementary evidence}} &
\multicolumn{3}{c}{\textbf{Primary evidence}} &
\multicolumn{1}{c}{\textbf{Overall}} \\
\cmidrule(lr){2-4}
\cmidrule(lr){5-7}
\cmidrule(l){8-8}

\textbf{Metric} &
\textbf{PetClinic} &
\textbf{StudAdvice} &
\textbf{Subtotal} &
\textbf{OpenMRS} &
\textbf{DZHW} &
\textbf{Subtotal} &
\textbf{Total} \\
\midrule

Cases     & 7     & 6     & 13    & 10    & 5     & 15    & 28    \\
GT        & 46    & 63    & 109   & 482   & 174   & 656   & 765   \\
TP        & 42    & 62    & 104   & 406   & 166   & 572   & 676   \\
FP        & 0     & 16    & 16    & 7     & 48    & 55    & 71    \\
FN        & 4     & 1     & 5     & 76    & 8     & 84    & 89    \\
\midrule

Precision & 1.000 & 0.795 & 0.867 & 0.983 & 0.776 & 0.912 & 0.905 \\
Recall    & 0.913 & 0.984 & 0.954 & 0.842 & 0.954 & 0.872 & 0.884 \\
F1        & 0.955 & 0.879 & 0.908 & 0.907 & 0.856 & 0.892 & 0.894 \\

\bottomrule
\end{tabular}
\end{table*}

The ground truth for the 15 cases on OpenMRS and DZHW
contains 656 impacted source-code constructs, of which
OrionFlow correctly identifies 572, with 55 false positives
(FPs) and 84 false negatives (FNs). This corresponds to a
precision of 0.912, a recall of 0.872, and an F1 score of 0.892.

The 13 cases on PetClinic and StudAdvice yield an aggregate precision
of 0.867, recall of 0.954, and F1 of 0.908. Across all 28 cases, the
ground truth contains 765 impacted constructs, with an overall precision
of 0.905, recall of 0.884, and F1 of 0.894. The similarity between the
two group-level F1 scores is descriptive only, since the applications
and the distribution of SCOs differ between the two groups.

Results also differ across individual applications. PetClinic and
OpenMRS exhibit particularly high precision, whereas StudAdvice and
DZHW show higher recall but lower precision. These differences indicate
that OrionFlow can be applied across both persistence technologies and
all four applications, although the precision--recall balance depends
on the application and on the schema changes exercised. Since only two
applications per persistence technology are evaluated, these differences
should not be interpreted as intrinsic differences between JPA and
Spring Data MongoDB. 
Overall, these results support the effectiveness of OrionFlow
(RQ1) and provide initial evidence for RQ2, which is further
examined through the operation-level analysis presented next.

\subsection{Analysis by Schema Change Operation}
\label{sec:sco-results}

To examine how effectiveness varies across SCOs,
Table~\ref{tab:sco-results} groups the 28 experimental
cases by SCO across the four applications.
This operation-level analysis complements the
application-level results and provides further evidence for RQ2.

\begin{table*}[!htb]
\centering
\footnotesize
\setlength{\tabcolsep}{3pt}
\caption{Effectiveness by schema change operation across the four
applications.}
\label{tab:sco-results}

\begin{tabular}{@{}lrrrrrrrr@{}}
\toprule
\textbf{SCO} &
\textbf{Cases} &
\textbf{GT} &
\textbf{TP} &
\textbf{FP} &
\textbf{FN} &
\textbf{Precision} &
\textbf{Recall} &
\textbf{F1} \\
\midrule
Rename entity       & 4 & 384 & 383 & 17 &  1 & 0.958 & 0.997 & 0.977 \\
Delete entity       & 4 & 178 & 174 & 15 &  4 & 0.921 & 0.978 & 0.948 \\
Rename feature      & 4 &  59 &  49 &  5 & 10 & 0.907 & 0.831 & 0.867 \\
Delete feature      & 4 &  36 &  21 & 24 & 15 & 0.467 & 0.583 & 0.519 \\
Move feature        & 1 &  18 &   3 &  0 & 15 & 1.000 & 0.167 & 0.286 \\
Cast attribute      & 4 &  23 &  15 &  3 &  8 & 0.833 & 0.652 & 0.732 \\
Promote attribute   & 1 &  22 &  12 &  1 & 10 & 0.923 & 0.545 & 0.686 \\
Cast reference      & 2 &  24 &   7 &  5 & 17 & 0.583 & 0.292 & 0.389 \\
Rename relationship & 2 &   3 &   2 &  0 &  1 & 1.000 & 0.667 & 0.800 \\
Delete relationship & 2 &  18 &  10 &  1 &  8 & 0.909 & 0.556 & 0.690 \\
\bottomrule
\end{tabular}
\end{table*}

Entity-level operations exhibit the strongest results. Rename entity
achieves an F1 score of 0.977, detecting 383 of the 384 ground-truth
constructs, while delete entity reaches an F1 of 0.948 with a recall
of 0.978. Rename feature also performs well, with precision of 0.907,
recall of 0.831, and F1 of 0.867.

Effectiveness is more moderate for several other operations.
Cast attribute obtains an F1 score of 0.732, while promote
attribute and delete relationship reach 0.686 and 0.690,
respectively. Their precision remains relatively high, but
recall is lower, indicating that a substantial fraction of
the expected impacts is not detected.

The lowest effectiveness results are observed for
delete feature, move feature, and cast reference.
Delete feature obtains 
an F1 score of 0.519, with both precision and recall below 0.6. 
In its single evaluated case, move feature detects only 3 of
18 expected constructs, although none of its findings is a
false positive. Cast reference similarly shows low recall, 
detecting 7 of 24 ground-truth constructs and obtaining 
an F1 score of 0.389. The concrete sources of these FPs and FNs 
are examined in Section~\ref{sec:error-analysis}.

These figures must be interpreted together with the number
of cases and ground-truth constructs represented by each SCO.
Rename and delete entity are exercised in all four applications
and together account for 562 of the 765 ground-truth constructs
(approximately 73\%), whereas move feature and promote attribute
are represented by a single case each, and rename relationship
contains only three ground-truth constructs across two cases.
This imbalance means that the aggregate effectiveness metrics
are dominated by entity-level operations, making the per-SCO
analysis essential for identifying limitations that are not
apparent from the overall results.

\subsection{Error Analysis}
\label{sec:error-analysis}

To identify the main sources of FPs and FNs, we manually
examined the effectiveness results.
The analysis revealed five recurring error patterns,
discussed below.

\paragraph{String-encoded references}
A source of FNs is the use of schema-related names as
string values. Although OrionFlow recognizes several common
persistence APIs and query representations, not every string can be
unambiguously associated with a schema element without risking additional FPs.
This limitation appears, for example,
in query and property-path expressions whose relation to the affected
feature depends on the surrounding API context. In OpenMRS, some
rename-feature impacts expressed through Criteria API property names
were therefore missed. 

\paragraph{Indirect semantic propagation}
Another source of FNs occurs when a schema change affects
code beyond the direct declaration, accessor, mapping, or query that
references the evolved element. Such dependencies may propagate through
service methods, DAO logic, intermediate values, or chains of method
calls. This is particularly visible for operations such as delete
feature and move feature. 
In several cases, OrionFlow detects the immediate field
and its direct uses but does not reach every higher-level
construct that may require review or adaptation.
The low recall observed for move feature, where only 3 of 18 expected
constructs were detected, is an extreme example of this limitation.

\paragraph{Call-graph and value-flow overpropagation}
The converse problem occurs when the analysis follows
dependencies that are semantically related to the affected
element but do not correspond to independently relevant
impacts of the SCO. The call-graph and 
value-flow mechanisms deliberately broaden the analysis
beyond direct references in order to recover indirect impacts, but this
can introduce FPs. Examples include generic helper methods,
equality or hierarchy-related methods, and callers whose execution
depends on an affected value without requiring any source-level
adaptation themselves. 
This effect was the main source of FPs in the delete-feature
case on DZHW. It illustrates the usual trade-off between
increasing recall through propagation and preserving the relevance 
of the reported locations to the schema change.

\paragraph{Generated and inferred constructs}

Framework-level and language-level mechanisms can also make
source-level impacts harder to identify accurately.
Lombok-generated accessors, inferred lambda or generic types,
and similar constructs may obscure the relationship between
schema elements and their uses in source code.
As a result, OrionFlow may produce FPs by reporting constructs
that do not require adaptation, or FNs by missing constructs
that are affected.
This phenomenon was observed mainly in StudAdvice and DZHW.
For example, in the StudAdvice delete-entity case,
OrionFlow reported locations involving inferred lambda types
that did not require source-code adaptation.

\paragraph{Persistence metadata and constraints}

Some FNs correspond to schema dependencies expressed in
persistence metadata or validation constraints.
For example, in the OpenMRS promote-attribute case,
OrionFlow missed the field and persistence mapping
of an attribute promoted to the entity identifier.
In the DZHW cast-attribute case, OrionFlow did not
detect a numeric validation constraint associated
with the attribute whose type was changed.
Such metadata and constraints may require review even
when other affected constructs are detected.
These limitations account for some of the missed impacts
observed for SCOs affecting entities and attributes.

Manual review identified three OrionFlow findings that corresponded to
genuine impacts omitted from the frozen ground truth, one each in
StudAdvice, DZHW, and OpenMRS. They were retained as FPs in
the reported metrics to preserve the pre-execution ground truth.
Including these impacts in the ground truth and reclassifying
the corresponding findings would increase the overall F1
score from 0.894 to 0.896, without changing the interpretation
of the results.

More generally, FPs and FNs have different practical
implications. FNs are especially problematic when they
correspond to direct schema dependencies, such as persistence
mappings, query references, or accesses to elements that must
be adapted after the SCO, since no warning is then provided
to the developer.
Missed impacts arising from longer semantic propagation
are less local and typically require more contextual
reasoning, although they were included in the ground
truth only when manual inspection established a specific
impact attributable to the SCO.
Most FPs, in contrast, increase the amount of code that
developers must inspect without identifying a specific
impact attributable to the SCO.
They therefore reduce the relevance of the feedback
and increase the developer's inspection effort.

Taken together, these patterns indicate that, in the evaluated
Java/Spring applications, OrionFlow is most reliable when schema
dependencies are explicit and covered by its analysis rules.
Its main limitations arise when dependencies are indirect,
encoded as strings, obscured by framework mechanisms,
or expressed through constructs not covered by the current analysis.

\subsection{Execution Cost}
\label{sec:execution-cost}

RQ3 evaluates whether the execution cost of OrionFlow is compatible
with its intended use in a CI workflow. 
For this purpose, we recorded the execution times of
selected workflow stages and the complete workflow for
the 15 final-evaluation cases on OpenMRS and DZHW.
Table~\ref{tab:execution-cost} reports the minimum, median,
and maximum observed times. 
The median characterizes typical execution cost
while reducing the influence of longer-running cases.

\begin{table}[!htb]
\centering
\small
\caption{Execution times for the 15 final-evaluation cases.}
\label{tab:execution-cost}
\begin{tabular}{lrrr}
\toprule
\textbf{Stage} &
\textbf{Min. (s)} &
\textbf{Median (s)} &
\textbf{Max. (s)} \\
\midrule
Query compilation  & 11.3 & 22.9 & 60.0 \\
Query evaluation   & 3.8  & 11.6 & 37.8 \\
Application build  & 63.5 & 85.7 & 115.1 \\
\midrule
Full workflow      & 142  & 213  & 307 \\
\bottomrule
\end{tabular}
\end{table}

The median duration of the complete workflow is 213 s,
with observed values ranging from 142 to 307 s.
Query evaluation itself is comparatively inexpensive,
with a median of 11.6 s, while application build
and query compilation account for a substantial part
of the end-to-end execution time.

These measurements support the feasibility of using
OrionFlow as a code-impact analysis step within the
evaluated CI setting. The observed execution cost is on
the order of minutes, which is compatible with an analysis
triggered after an Orion script is committed.
This answers RQ3 positively for the applications and
CI environment considered in this study.

However, execution time may depend on application size,
build configuration, CodeQL database characteristics,
cache state, and the underlying CI infrastructure.
The results therefore do not establish how execution
cost varies with application size or CI configuration.


\subsection{Threats to Validity}
\label{sec:threats}

\paragraph{Construct validity}
Effectiveness is evaluated at the level of impacted source-code
constructs rather than individual CodeQL alerts.
Multiple alerts referring to the same construct are counted
only once. However, determining whether source-code
locations represent distinct constructs and whether a
dependency constitutes a specific impact attributable to
an SCO involves manual judgement and may affect the
resulting TP, FP, and FN counts.

The ground truth was constructed through AI-assisted
identification of candidate impacts followed by manual
validation. Both steps may introduce omissions or
classification errors, particularly for indirect dependencies.
Omitted ground-truth constructs detected by OrionFlow may
be counted as FPs, whereas constructs missed by both the
ground-truth construction process and OrionFlow may lead
to an overestimation of recall.
Three genuine impacts identified after the ground truth
was frozen were retained as FPs rather than added
retrospectively.

Finally, precision, recall, and F1 assess the detection
of affected constructs, not whether each finding requires
code modification or whether a subsequent adaptation
would be correct. OrionFlow does not automatically
adapt application code.

\paragraph{Internal validity}

PetClinic and StudAdvice were used to develop and refine
OrionFlow, so their results may be influenced by this process.
They are therefore treated as complementary rather than
primary evidence of effectiveness.
Before the final evaluation on OpenMRS and DZHW, the
detector was frozen, and the source-code scopes, SCO cases,
and ground truths were established.
The detector was not modified in response to the observed
results.

The experimental SCO cases were selected manually, which
may have favoured schema changes with more readily
identifiable code impacts. Different selections could yield
different results.
Each experimental case involves a single SCO to allow
findings to be attributed to individual operations.
Although sequential processing of multiple SCOs was tested
separately, its impact-detection effectiveness is not
captured by the reported precision, recall, and F1 values.

\paragraph{External validity}

The evaluation includes four Java/Spring applications and two
persistence technologies, JPA and Spring Data MongoDB.
Although they differ substantially in size
and structure, they cannot represent the diversity of Java/Spring
systems and database-access patterns.
Moreover, only one application was used for the final
evaluation of each persistence technology, so differences
between OpenMRS and DZHW should not be interpreted as
general differences between JPA and Spring Data MongoDB.
Since both instantiations share the Java/Spring analysis layer,
the results do not establish effectiveness for other programming
languages or application frameworks.

The evaluated implementation supports only a subset of Orion SCOs.
Purely additive operations fall outside its baseline-oriented
impact-detection focus, while other SCOs are not yet supported.
The results therefore cannot be generalized to the entire
Orion SCO taxonomy.

The persistence-specific analysis focuses on statically
identifiable schema references and selected framework idioms.
Dynamically assembled queries, native SQL in the JPA
instantiation, reflective accesses, and other schema references
that cannot be statically associated with the affected element
may remain undetected. Applications relying heavily on such
mechanisms may therefore exhibit lower recall.

\paragraph{Conclusion validity}

The primary effectiveness results are based on the 15
final-evaluation cases on OpenMRS and DZHW, comprising
656 ground-truth constructs. Results aggregated over all
four applications are used only for complementary
descriptive analyses, since PetClinic and StudAdvice
were used during detector development and refinement.

Per-SCO results should be interpreted with care, as the
number of cases and impacted constructs varies across
SCO types. Some were evaluated in all four applications,
whereas others were represented by only one or two cases.
Moreover, aggregate metrics give greater weight to cases
with more impacted constructs.
Consequently, per-SCO precision, recall, and F1 values
suggest useful behavioural patterns, but are not equally
well supported across SCO types.

Finally, the execution-time measurements support
conclusions about feasibility in the evaluated CI setting,
but do not establish how execution cost varies with
application size or CI configuration.

\section{Conclusions and Future Work}
\label{sec:conclusions}

This work shows that platform-independent SCOs can
serve not only to drive schema and data evolution, but also as a
systematic basis for analysing their impact on application code.
By translating Orion SCOs into persistence-specific CodeQL analyses,
OrionFlow separates the specification of schema evolution from the
technology-specific mechanisms required to detect its consequences in
source code. The JPA and Spring Data MongoDB instantiations show that
a common platform-independent schema-change language
can drive code-impact analysis for different database
paradigms, while the concrete analysis rules remain
specific to each persistence technology.

The empirical evaluation also shows that such generated analyses can
provide useful feedback within a CI workflow. On the final evaluation
cases, OrionFlow achieved a precision of 0.912, a recall of 0.872, and
an F1 score of 0.892 at the level of affected source-code constructs.
These results indicate that the approach can identify most relevant
impacts while producing relatively few false positives.
At the same time, the observed false negatives and false positives
reveal limitations of the evaluated static analyses, particularly for
references encoded in strings, indirect semantic dependencies, and
value- or call-flow propagation.
Overall, the results suggest that schema-aware static
analysis can help developers identify source-code constructs
potentially affected by a proposed schema change, although
developer judgement remains necessary to determine whether
and how these constructs should be adapted.
The median end-to-end execution time of 213 seconds
further supports feasibility in the evaluated CI setting.

Several directions follow from these results. First, the approach
should be instantiated for additional persistence technologies and
database paradigms, both to broaden its practical applicability and to
further assess how much of the generation architecture can be reused.
The analysis could also be extended with SCO-specific
propagation rules to better identify indirect impacts
across method calls and data flows, while limiting the
false positives caused by overly broad propagation.
This direction is particularly motivated by the low
recall observed in the evaluated move-feature case.
Further improvements could address dynamically constructed
schema references.

A further direction is to move from impact identification towards
assisted code adaptation. Some impacts admit relatively mechanical
transformations, whereas others require application-specific or
semantic decisions. This suggests combining automatically generated
repairs for well-defined cases with developer guidance for the
remaining ones. Large language models could complement this process by
using the Orion SCO, the source-code context, and the impacts identified
by static analysis to propose candidate adaptations. In such a setting,
CodeQL would provide the schema-aware evidence and localization, while
AI-based techniques could help generate or explain possible changes,
with the resulting adaptations remaining subject to validation.

Finally, broader evaluations involving additional applications,
persistence technologies, and schema-change scenarios would provide
further evidence about the applicability of the approach and help
characterize which kinds of schema-to-code dependencies can be handled
reliably through generated static analysis.

\section*{Acknowledgements}

This work was supported by project PID2020-117391GB-I00,
funded by MICIU/AEI/10.13039/501100011033 (Spain),
and co-funded by ERDF/EU.

\section*{Declaration of generative AI and
AI-assisted technologies in the manuscript
preparation process}

During the preparation of this manuscript, the
authors used ChatGPT (OpenAI) to assist in
revising and improving the clarity, organization,
and wording of portions of the text. After using
this tool, the authors reviewed and edited the
content as needed and take full responsibility
for the content of the publication.

\bibliographystyle{elsarticle-num}
\bibliography{bib}

\end{document}